\documentclass[
reprint,
aps,
prb,
floatfix,
superscriptaddress,
frontmatterverbose,
amsmath,
amssymb]{revtex4-2}

\usepackage{graphicx}
\usepackage{etoolbox}
\usepackage{booktabs}
\usepackage{xcolor}
\usepackage[hidelinks]{hyperref}

\newcommand{\bvec}[1]{\boldsymbol{#1}}
\AtBeginEnvironment{figure*}{\linespread{1}}

\makeatletter
\preprintsty@sw{%

  \@booleantrue\titlepage@sw
}{}
\makeatother

\begin{document}
\raggedbottom
\title{Learning compact equivariant Hamiltonians for large-scale electronic structure across the magnetic symmetry hierarchy}

\author{Tao Xia}
\affiliation{School of Artificial Intelligence and Data Science, University of Science and Technology of China, Hefei 230026, China}
\affiliation{Suzhou Institute for Advanced Research, University of Science and Technology of China, Suzhou 215123, China}

\author{Jijie Zou}
\affiliation{Centre for Nanoscale Science and Technology, Academy for Advanced Interdisciplinary Studies, Peking University, Beijing 100871, China}

\author{Qiangqiang Gu}
\email{guqq@ustc.edu.cn}
\affiliation{School of Artificial Intelligence and Data Science, University of Science and Technology of China, Hefei 230026, China}
\affiliation{Suzhou Institute for Advanced Research, University of Science and Technology of China, Suzhou 215123, China}
\affiliation{Suzhou Big Data \& AI Research and Engineering Center, Suzhou 215123, China}

\begin{abstract}
Large-scale magnetic electronic-structure calculations require accurate, efficient first-principles Hamiltonian representations. Neural Hamiltonians constrained only by joint spin--lattice rotations do not guarantee independent spin-rotation equivariance without spin--orbit coupling (SOC), while multi-zeta bases yield wide spectra and ill-conditioned overlaps slowing linear-scaling solvers. Here we introduce DeePTB-Spin to learn compact Hamiltonians across this symmetry hierarchy. Its nonrelativistic branch enforces independent spatial and spin-rotation equivariance ($\mathrm E(3)_{\mathrm{space}}\times\mathrm{SO}(3)_{\mathrm{spin}}\times\{I,\mathcal T\}$), central to altermagnets, while a switchable SOC correction respects its joint-rotation subgroup. A compact valence basis compresses spectral widths and overlap conditioning. Trained solely on small spin-constrained density functional theory cells, DeePTB-Spin achieves millielectronvolt accuracy on thousand-atom benchmarks and accelerates resolution-matched linear-scaling spectral evaluation by one to over two orders of magnitude. Spanning both equivariance regimes, it resolves thermal spin--lattice spectra in strong-SOC CrI$_3$ and corrugation-controlled hybridization in relativistic twisted CrSBr, while preserving independent spin symmetry across nodal degeneracies, hundred-nanometre walls and million-atom merons in altermagnetic MnTe.
\end{abstract}

\keywords{Electronic structure, machine learning, spin groups, altermagnetism, twisted magnets, tight~binding}

\maketitle

\phantomsection\label{sec:intro}

The electronic structure of magnetic materials is governed by the interplay of crystal symmetry, exchange interactions and spin--orbit coupling (SOC). Across spintronic devices, two-dimensional van der Waals heterostructures and the recently established class of altermagnets, spatially varying noncollinear spin textures---including domain walls, moir\'e domains, vortices and thermally disordered spin--lattice states---shape band-edge hybridization, spin polarization and transport~\cite{Parkin2004TMR,Parkin2008Racetrack,Nagaosa2013Skyrmions,Nakatsuji2015Mn3Sn,Wadley2016AFM,Gong2017CGT,Burch2018vdW,Smejkal2022PRX,Smejkal2022Emerging}. Yet these textures naturally extend over tens to hundreds of nanometres ($10^3$--$10^6$ atoms), whereas first-principles noncollinear spin-constrained density functional theory (cDFT) is typically restricted by cubic diagonalization scaling and demanding magnetic self-consistency to $10^2$--$10^3$ atoms~\cite{Ozaki2003,Kurz2004cDFT,Ma2015cDFT,Li2023xDeepH,Song2024TwistCrSBr}. Bridging this gap requires electronic-structure methods that retain \emph{ab initio} fidelity across mesoscopic length scales.

Exploiting the nearsightedness of electronic matter~\cite{Kohn1996Nearsighted,Prodan2005Nearsighted}, machine-learned electronic-structure models predict localized real-space Hamiltonians directly from local atomic environments, bypassing self-consistent field iterations~\cite{Schutt2019SchNOrb,Unke2021PhiSNet,Li2022DeepH,Gong2023DeepHE3,Zhong2023HamGNN,Gu2024DeePTB,Zhou2025SLEM,Wang2026DeepH2,Yuan2026DeepHR,Zhong2026UniHamGNN,Huang2026UniHam}. Extensions to magnetic materials have established equivariant Hamiltonian representations incorporating local magnetic moments~\cite{Li2023xDeepH,Zhong2023Magnetic,Yu2026UHamGNN}, yet extending magnetic neural Hamiltonians across symmetry regimes and length scales raises two fundamental challenges. First, magnetic electronic structure obeys a symmetry hierarchy: dominant nonrelativistic exchange leaves the electronic spectrum invariant under a common rotation of all magnetic moments at fixed atomic coordinates---the continuous symmetry underlying spin-group theory and symmetry-protected degeneracies in altermagnets~\cite{Litvin1974,Liu2022SpinGroup,Smejkal2022PRX,Smejkal2022Emerging,Xiao2024PRX,Chen2024PRX,Jiang2024PRX,Liu2024PRL,Chen2026NatPhys}---whereas relativistic SOC locks spin to the lattice and reduces this symmetry to its joint spin--lattice rotation subgroup. Formulating magnetic networks solely under the joint-rotation subgroup matches the relativistic regime, yet leaves independent spin-rotation invariance to be learned approximately from data rather than built into the representation---an approximation that becomes increasingly consequential for symmetry-protected degeneracies and weak responses across broad spin textures. A general neural Hamiltonian framework must therefore accommodate distinct equivariance requirements, with the nonrelativistic limit imposing a stronger constraint than joint rotational equivariance alone.

Second, linear-scaling prediction of sparse Hamiltonians does not by itself guarantee efficient evaluation of electronic observables. Conventional multi-zeta atomic-orbital bases introduce deep semicore and high-lying virtual states together with poorly conditioned overlap matrices. The resulting large spectral widths increase the polynomial order required to achieve a target energy resolution, while poor overlap conditioning further increases the cost of applying the inverse square root of the overlap matrix. Both effects impede linear-scaling spectral solvers~\cite{Goedecker1999LinearScaling} such as the kernel polynomial method (KPM)~\cite{Weisse2006} at $10^4$--$10^6$ atoms.

Here we introduce DeePTB-Spin, a framework for learning compact equivariant Hamiltonians across the magnetic symmetry hierarchy. DeePTB-Spin combines a branch equivariant under independent spatial and spin rotations with a joint-equivariant correction that accommodates SOC; both branches act across all four spinor Pauli channels, and their sum respects the symmetry of the chosen relativistic or nonrelativistic reference. Simultaneously, contracting full-basis cDFT operators into a compact single-zeta polarized (SZP) valence basis anchored to frontier states~\cite{Marzari2012Wannier,Souza2001Disentanglement} compresses both spectral width and overlap condition number, making linear-scaling electronic-structure calculations tractable across orders of magnitude in system size. Trained solely on small cDFT cells, DeePTB-Spin transfers with millielectronvolt accuracy to thousand-atom benchmarks and enables mesoscopic studies across three distinct magnetic regimes: noncollinear spin textures and thermal disorder in strong-SOC monolayer CrI$_3$~\cite{Huang2017MonolayerCrI3}; stacking- and corrugation-controlled band edges in relativistic small-angle twisted bilayer CrSBr~\cite{Wilson2021CrSBr,BoixConstant2024CrSBr,Li2025MagnetoMoire}; and domain walls, meron cores and million-atom vortex--antivortex lattices in nonrelativistic altermagnetic MnTe~\cite{Lee2024MnTe,Krempasky2024NodalMnTe,Amin2024MnTeWalls,Kravchuk2025DomainTextures}.

\section{Results}\label{sec:results}

\subsection{Theoretical framework and equivariant architecture}\label{sec:model}

\begin{figure*}[tp]
\centering
\includegraphics[width=\linewidth]{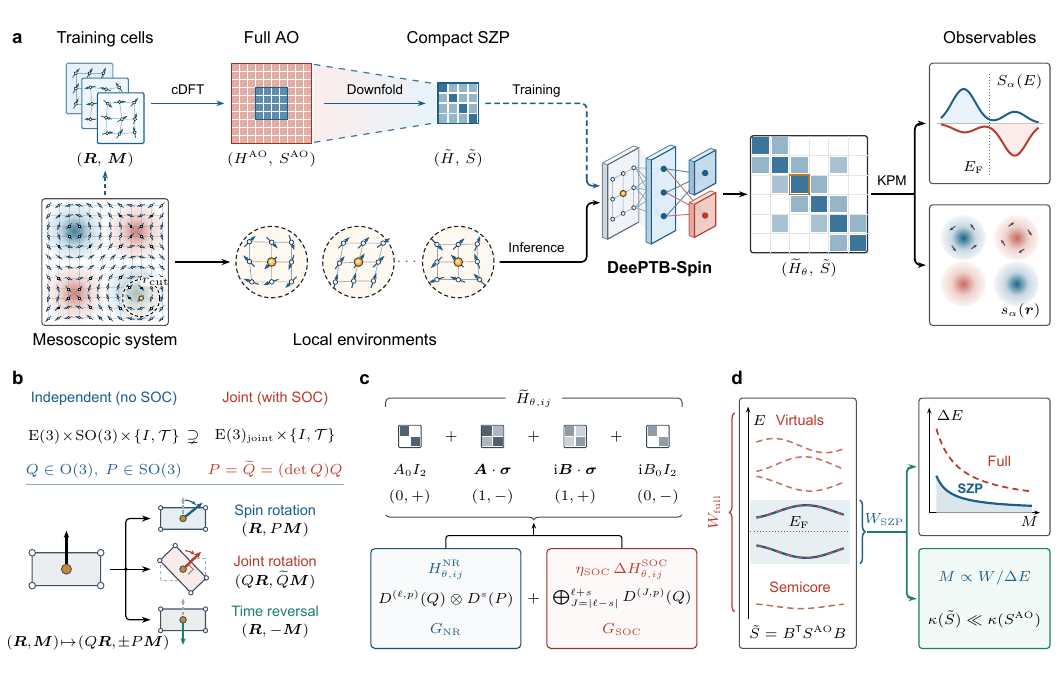}
\caption{\textbf{Multiscale workflow, symmetry hierarchy, Pauli decomposition and spectral compression in DeePTB-Spin.}
\textbf{a}, Overview of the multiscale workflow: trained on refined compact valence Hamiltonians $\tilde H$ (with $\tilde S$ evaluated analytically via radial contraction $B$) downfolded from small-cell cDFT operators $(H^{\mathrm{AO}},S^{\mathrm{AO}})$ ($10$--$10^2$ atoms; upper track), DeePTB-Spin maps local environments within cutoff $r_{\mathrm{cut}}$ of mesoscopic spin textures $(\bvec R,\bvec M)$ ($10^3$--$10^6$ atoms; lower track) onto block-sparse spinor Hamiltonians $(\widetilde H_\theta,\tilde S)$ for band-structure and linear-scaling kernel polynomial method (KPM) evaluations of spin-projected density of states $S_\alpha(E)$ and real-space spin spectral weights $s_\alpha(\bvec r)$.
\textbf{b}, Symmetry hierarchy $G_{\mathrm{NR}}=\mathrm E(3)_{\mathrm{space}}\times\mathrm{SO}(3)_{\mathrm{spin}}\times\{I,\mathcal T\}\supsetneq G_{\mathrm{SOC}}=\mathrm E(3)_{\mathrm{joint}}\times\{I,\mathcal T\}$ (with $I$ the identity and $\mathcal T$ time reversal) illustrated on a magnetic lattice motif $(\bvec R,\bvec M)$: pure spin rotations $P\in\mathrm{SO}(3)_{\mathrm{spin}}$ rotate magnetic moments at fixed lattice coordinates ($(\bvec R,P\bvec M)$; exact under $G_{\mathrm{NR}}$, broken when spin--orbit coupling (SOC) is active), joint operations $(Q,\tilde Q)$ ($Q\in\mathrm O(3)$, $\tilde Q=(\det Q)Q$, together with spatial translations) transform atomic positions as $Q\bvec R$ and axial moments as $\tilde Q\bvec M$ (preserved under both $G_{\mathrm{SOC}}$ and $G_{\mathrm{NR}}$), and time reversal $\mathcal T$ reverses all moments at fixed lattice ($(\bvec R,-\bvec M)$; common to both groups).
\textbf{c}, Four-channel Pauli decomposition $\widetilde H_{\theta,ij}=(A_0+\mathrm i B_0)\otimes I_2+(\bvec A+\mathrm i\bvec B)\cdot\bvec\sigma$ classified by spin rank $s\in\{0,1\}$ and moment-reversal parity $\tau=\pm 1$, combining the factorized nonrelativistic branch $H_\theta^{\mathrm{NR}}$ transforming as $D^{(\ell,p)}(Q)\otimes D^s(P)$ under $G_{\mathrm{NR}}$ with the $\eta_{\mathrm{SOC}}$-gated relativistic correction $\Delta H_\theta^{\mathrm{SOC}}$ coupling spatial and spin angular momenta ($D^{(\ell,p)}(Q)\otimes D^s(\tilde Q)\cong\bigoplus_{J=|\ell-s|}^{\ell+s}D^{(J,p)}(Q)$) under $G_{\mathrm{SOC}}$.
\textbf{d}, Compact valence projection: radial contraction $B$ projects full double-zeta polarized (DZP) or triple-zeta doubly polarized (TZDP) operators $(H^{\mathrm{AO}},S^{\mathrm{AO}})$ onto a compact single-zeta polarized (SZP) valence basis $(\tilde H,\tilde S)$ ($\tilde S=B^{\mathsf T}S^{\mathrm{AO}}B$), preserving frontier bands around $E_{\mathrm F}$ while removing deep semicore and high-lying virtual states so that $W_{\mathrm{SZP}}\ll W_{\mathrm{full}}$ and $\kappa(\tilde S)\ll\kappa(S^{\mathrm{AO}})$. The reduced spectral width $W$ lowers the Chebyshev order required for a given energy resolution ($M\propto W/\Delta E$, shifting $\Delta E(M)$ downward for SZP), while improved overlap conditioning separately reduces the polynomial degree required to apply $\tilde S^{-1/2}$.}
\label{fig:overview}
\end{figure*}

In a noncollinear magnetic crystal specified by atomic coordinates $\bvec R$ and local magnetic moments $\bvec M$, the low-energy electronic structure is governed by a localized real-space spinor Kohn--Sham Hamiltonian $H(\bvec R,\bvec M)$ and overlap $S(\bvec R)$. Because electronic matter is nearsighted, each real-space block depends only on the structural and magnetic environment within a finite interaction cutoff $r_{\mathrm{cut}}$; local operators learned from small-cell cDFT can therefore assemble block-sparse Hamiltonians $(\widetilde H_\theta,\tilde S)$ directly across mesoscopic spin textures of $10^3$--$10^6$ atoms to evaluate spin-projected spectra $S_\alpha(E)$ and real-space spin spectral weights $s_\alpha(\bvec r)$ (Fig.~\ref{fig:overview}a). Realizing this multiscale transfer with \emph{ab initio} fidelity and linear-scaling efficiency rests on two physical principles: encoding the continuous spin-space symmetry hierarchy into the operator representation (Fig.~\ref{fig:overview}b,c), and projecting the full-basis cDFT operators onto a compact, well-conditioned SZP valence basis (denoted by tildes; Fig.~\ref{fig:overview}a,d).

We first formalize the continuous symmetry hierarchy of the magnetic Hamiltonian (Fig.~\ref{fig:overview}b). Without SOC, the electronic Hamiltonian obeys the nonrelativistic spin-space group $G_{\mathrm{NR}}=\mathrm E(3)_{\mathrm{space}}\times\mathrm{SO}(3)_{\mathrm{spin}}\times\{I,\mathcal T\}$, where $I$ is the identity operator and $\mathcal T$ denotes time reversal: global spin rotations $P\in\mathrm{SO}(3)_{\mathrm{spin}}$ act purely in spinor space at fixed crystal coordinates---inducing unitary similarity transformations that leave all band energies invariant---while spatial Euclidean operations $(Q,\bvec t)\in\mathrm E(3)_{\mathrm{space}}$ ($Q\in\mathrm O(3)$, $\bvec t\in\mathbb R^3$) transform atomic positions as $Q\bvec R+\bvec t$ and orbital indices independently, and antiunitary time reversal $\Theta=(I_{\mathrm{orb}}\otimes\mathrm i\sigma_y)K$ ($K$, complex conjugation) reverses all moments ($\bvec M\mapsto-\bvec M$). When relativistic SOC is active, spin locks axially to crystal rotations and reflections via $\tilde Q=(\det Q)Q\in\mathrm{SO}(3)$, reducing the symmetry to $G_{\mathrm{SOC}}=\mathrm E(3)_{\mathrm{joint}}\times\{I,\mathcal T\}$. To encode this hierarchy within one architecture, DeePTB-Spin represents the predicted Hamiltonian as $\widetilde H_\theta(\bvec R,\bvec M)=H_\theta^{\mathrm{NR}}(\bvec R,\bvec M)+\eta_{\mathrm{SOC}}\,\Delta H_\theta^{\mathrm{SOC}}(\bvec R,\bvec M)$, gated by the system-level switch $\eta_{\mathrm{SOC}}\in\{0,1\}$. The two branches therefore satisfy
\begin{equation}
\begin{aligned}
H_\theta^{\mathrm{NR}}(Q\bvec R+\bvec t,P\bvec M) &= D\,H_\theta^{\mathrm{NR}}(\bvec R,\bvec M)\,D^\dagger,\\[3pt]
\Delta H_\theta^{\mathrm{SOC}}(Q\bvec R+\bvec t,\tilde Q\bvec M) &= D_J\,\Delta H_\theta^{\mathrm{SOC}}(\bvec R,\bvec M)\,D_J^\dagger,\\[3pt]
\widetilde H_\theta(\bvec R,-\bvec M) &= \Theta\,\widetilde H_\theta(\bvec R,\bvec M)\,\Theta^{-1},
\end{aligned}
\label{eq:symmetry}
\end{equation}
where $D\equiv D(Q,P)=D_{\mathrm{orb}}(Q)\otimes U(P)$ and $D_J\equiv D(Q,\tilde Q)$. The representation $D$ pairs real orthogonal orbital transformations with an $\mathrm{SU}(2)$ spinor lift $U(P)$. Together with atomic-permutation equivariance and the analytical spin-independent overlap $\tilde S(\bvec R)\otimes I_2$, equation~\eqref{eq:symmetry} preserves the discrete spin-group (when $\eta_{\mathrm{SOC}}=0$) or magnetic-space-group (when $\eta_{\mathrm{SOC}}=1$) symmetries possessed by the input configuration $(\bvec R,\bvec M)$. Because training supervises the total Hamiltonian, equation~\eqref{eq:symmetry} specifies transformation laws rather than a unique physical assignment of contributions compatible with both symmetry groups.

Each atomic-orbital pair between sites $i$ and $j$ contributes a $2\times 2$ spin matrix; collecting orbital pairs into a site block $\widetilde H_{\theta,ij}(\bvec R,\bvec M)$ expands uniquely into four Pauli channels with real orbital matrices $(A_0,B_0,\bvec A,\bvec B)$, classified by spin rank $s\in\{0,1\}$ and moment-reversal parity $\tau=\pm 1$ (Fig.~\ref{fig:overview}c):
\begin{equation}
\medmuskip=2mu
\thickmuskip=3mu
\begin{aligned}
\widetilde H_{\theta,ij}(\bvec R,\bvec M) &= \bigl[A_{0,ij}(\bvec R,\bvec M)+\mathrm i\,B_{0,ij}(\bvec R,\bvec M)\bigr]\otimes I_2\\[3pt]
&\mathrel{+} \bigl[\bvec A_{ij}(\bvec R,\bvec M)+\mathrm i\,\bvec B_{ij}(\bvec R,\bvec M)\bigr]\cdot\bvec\sigma ,
\end{aligned}
\label{eq:split}
\end{equation}
where Hermiticity enforces $\widetilde H_{\theta,ji}(-\bvec L)=\widetilde H_{\theta,ij}(\bvec L)^\dagger$ across reciprocal directed pairs separated by lattice translation $\bvec L$, and $\Theta$ assigns $(+,-,-,+)$ parities to the real orbital blocks $(A_0,B_0,\bvec A,\bvec B)$ (Methods, Supplementary Section~S1 and Supplementary Table~S1). Under $G_{\mathrm{NR}}$, $A_0\otimes I_2$ $(0,+1)$ and $\mathrm i B_0\otimes I_2$ $(0,-1)$ are spin scalars governing crystal-field hopping, isotropic magnetostructural shifts and terms allowed by noncoplanar scalar spin chirality, whereas $\bvec A\cdot\bvec\sigma$ $(1,-1)$ and $\mathrm i\bvec B\cdot\bvec\sigma$ $(1,+1)$ transform as spin vectors encoding nonrelativistic exchange, altermagnetic spin splitting and chiral spin-triplet hopping. Activating $\Delta H_\theta^{\mathrm{SOC}}$ ($\eta_{\mathrm{SOC}}=1$) couples orbital and spin angular momenta ($\ell\otimes s\to J$) across all four channels under $G_{\mathrm{SOC}}$, accommodating lattice-locked relativistic SOC and magnetization-dependent anisotropic corrections within a unified operator representation.

\begin{figure*}[tp]
\centering
\includegraphics[width=\linewidth]{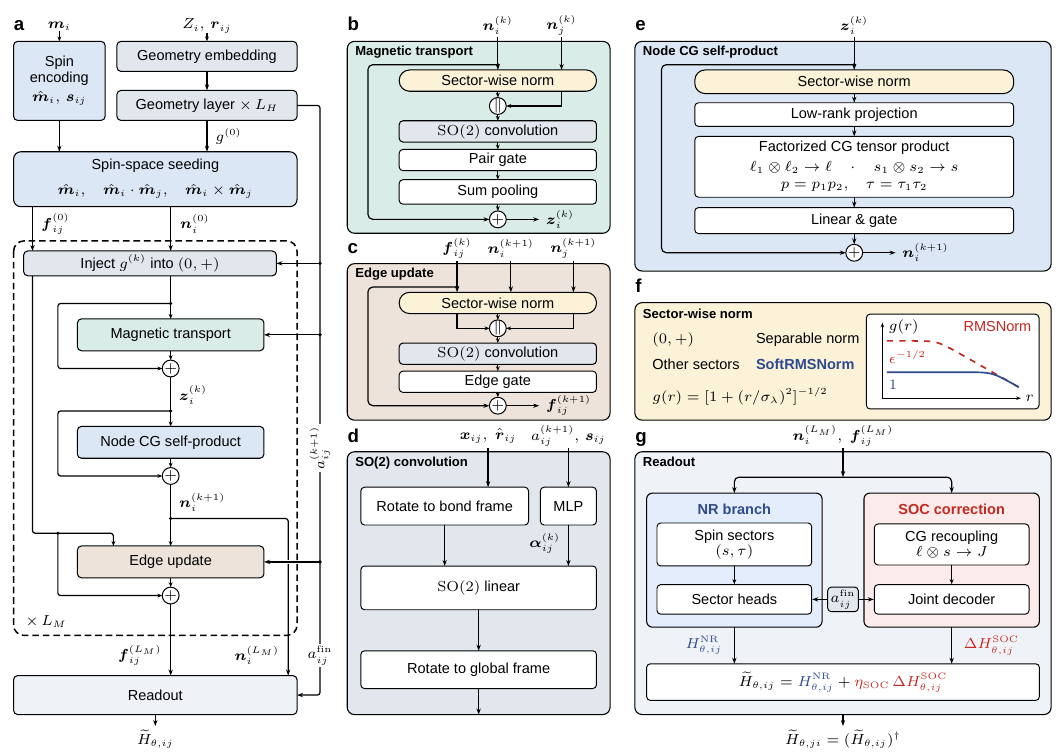}
\caption{\textbf{Equivariant neural architecture of DeePTB-Spin.}
\textbf{a}, Geometry layers process embedded atomic species and relative positions. The first layer supplies $g^{(0)}$ for seeding node and edge features with rescaled moments $\hat{\bvec m}_i=\bvec m_i/m_{\mathrm{ref}}$, including moment dot and cross products on edges. Subsequent magnetic stages inject stage-wise geometry features $g^{(k)}$ into the time-even scalar sector $(0,+)$, and terminal node and edge features enter the readout in \textbf{g}.
\textbf{b}, Magnetic transport combines gated neighbour messages via sum pooling.
\textbf{c}, Edge update combines the incoming edge with updated endpoint nodes, sharing the $\mathrm{SO}(2)$ convolution structure in \textbf{d} with separate learned parameters.
\textbf{d}, $\mathrm{SO}(2)$ convolution. Concatenated features $\bvec x_{ij}$ from \textbf{b} or \textbf{c} rotate into the bond frame defined by $\hat{\bvec r}_{ij}$ with spin components held fixed, pass through a parity-preserving $\mathrm{SO}(2)$ linear layer scaled by multilayer perceptron (MLP) weights $\bvec{\alpha}_{ij}^{(k)}$ generated from geometry latents $a_{ij}^{(k+1)}$ and spin invariants $\bvec s_{ij}$, and rotate back to the global frame.
\textbf{e}, Factorized spatial--spin Clebsch--Gordan (CG) self-product coupling low-rank projections of each node tensor with output parities $p=p_1p_2$ and $\tau=\tau_1\tau_2$, followed by a gated equivariant linear update.
\textbf{f}, Sector-wise normalization radial gain $g(r)$ versus sector root-mean-square amplitude $r$ on log--log axes. The solid blue curve shows SoftRMSNorm ($\sigma_\lambda=1$) and the dashed red curve shows standard RMSNorm ($\epsilon=10^{-5}$).
\textbf{g}, Both readouts use the final geometry latent $a_{ij}^{\mathrm{fin}}$. The NR branch decodes separate $(s,\tau)$ sectors into $H_{\theta,ij}^{\mathrm{NR}}$. The SOC correction recouples spatial and spin indices to produce $\Delta H_{\theta,ij}^{\mathrm{SOC}}$. The network sums the two outputs with the switch $\eta_{\mathrm{SOC}}$ and enforces Hermiticity across reciprocal edges.}
\label{fig:architecture}
\end{figure*}

DeePTB-Spin realizes this symmetry decomposition through a two-stage equivariant graph neural network (Fig.~\ref{fig:architecture}). A nonmagnetic $\mathrm O(3)$ geometry backbone first encodes interatomic displacements via $\mathrm{SO}(2)$ convolutions to supply stage-wise structural features and invariant edge latents (Fig.~\ref{fig:architecture}a). Magnetic message passing then propagates real node and edge tensors indexed by $\lambda=(\ell,p,s,\tau)$, keeping spatial representations $(\ell,p)$ factorized from spin rank $s$ and moment-reversal parity $\tau$. Across each magnetic stage, $\mathrm{SO}(2)$ message transport and edge updates---conditioned on geometry latents and pairwise spin invariants (Fig.~\ref{fig:architecture}b--d)---alternate with factorized on-site Clebsch--Gordan self-products (Fig.~\ref{fig:architecture}e). In all magnetic sectors $(s,\tau)\neq(0,+1)$, standard root-mean-square normalization is replaced by sector-wise SoftRMSNorm (Fig.~\ref{fig:architecture}f), whose smooth linear small-signal response avoids the $\epsilon^{-1/2}$ amplification of weak spin canting near collinearity and suppresses zero-shot domain-wall errors (Methods, Supplementary Section~S2.3, Supplementary Fig.~S1 and Supplementary Table~S3). Finally, an independent spin-space readout decodes $(A_0,B_0,\bvec A,\bvec B)$ directly from separate $(s,\tau)$ sectors to form $H_\theta^{\mathrm{NR}}$, while the $\eta_{\mathrm{SOC}}$-gated joint readout recouples $\ell$ and $s$ via Clebsch--Gordan tensor products to add $\Delta H_\theta^{\mathrm{SOC}}$ (Fig.~\ref{fig:architecture}g).

The second principle---compact valence-basis projection---reduces the cost of resolving frontier electronic states at mesoscopic scales (Fig.~\ref{fig:overview}d). Standard multi-zeta cDFT reference bases---double-zeta polarized (DZP) and triple-zeta doubly polarized (TZDP)---include deep semicore states, diffuse outer shells and high-lying virtual bands that contribute minimally to frontier magnetism yet inflate both the generalized spectral width $W_{\mathrm{full}}$ and overlap condition number $\kappa(S^{\mathrm{AO}})$. At fixed energy resolution, the spectral width determines the order of the outer KPM expansion ($M\propto W/\Delta E$), whereas the overlap condition number controls the cost of applying the inverse square root of the metric~\cite{Weisse2006}. DeePTB-Spin contracts full-basis operators $(H^{\mathrm{AO}},S^{\mathrm{AO}})$ onto a shared SZP valence basis $(\tilde H,\tilde S)$ through a fixed per-species radial contraction $B$ ($\tilde S=B^{\mathsf T}S^{\mathrm{AO}}B$) followed by symmetry-projected Gauss--Newton refinement anchored to frontier eigenstates around $E_{\mathrm F}$ (Methods and Supplementary Sections~S1 and~S3). Removing semicore and high-lying virtual states substantially compresses both the spectral width and the overlap condition number while preserving gauge-smooth real-space blocks for neural learning.

\subsection{Accuracy, spin-space symmetry and million-atom scalability}\label{sec:benchmarks}

\begin{figure*}[tp]
\centering
\includegraphics[width=\linewidth]{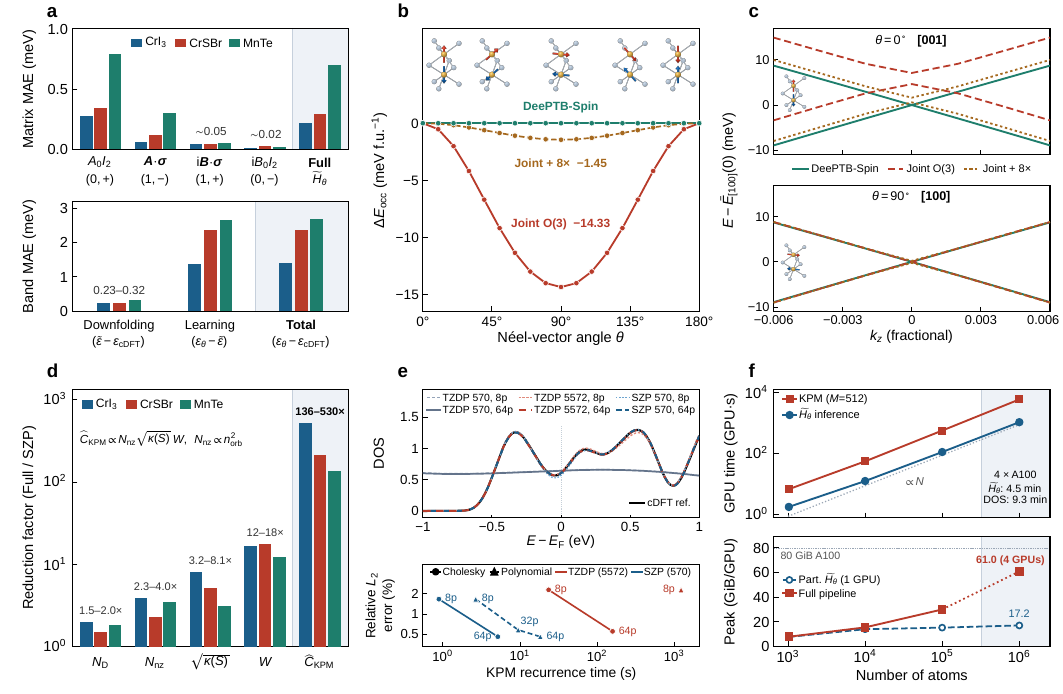}
\caption{\textbf{Prediction accuracy, spin-rotation symmetry and million-atom GPU scalability.}
\textbf{a}, Held-out Hamiltonian matrix mean absolute error (MAE) across the four Pauli sectors $(s,\tau)$ and full operator $\widetilde H_\theta$ (top; imaginary vector and scalar channels $0.048$--$0.056$ and $0.014$--$0.025\,\mathrm{meV}$). The lower panel compares three separately evaluated $[-2,2]\,\mathrm{eV}$ frontier-band MAEs measuring the discrepancy between the compact label and cDFT $(\tilde\varepsilon-\varepsilon_{\mathrm{cDFT}})$, between the model and compact label $(\varepsilon_\theta-\tilde\varepsilon)$, and between the model and cDFT $(\varepsilon_\theta-\varepsilon_{\mathrm{cDFT}})$; these absolute-error metrics are not additive.
\textbf{b}, Change in the sum of occupied eigenvalues per formula unit of MnTe without SOC as the Néel vector rotates from $[001]$ through $[100]$ to $[00\bar{1}]$ at fixed lattice geometry. The reference is $\theta=0^\circ$. Points mark calculations at $10^\circ$ intervals. Joint O(3) enforces joint spatial and spin rotations throughout the network. Joint $+8\times$ adds eightfold augmentation with Haar-random spin rotations.
\textbf{c}, MnTe bands 20 and 21 across the $k_z=0$ nodal plane at fractional $(k_x,k_y)=(0.20,0.12)$ for $[001]$ (top) and $[100]$ (bottom). Both orientations use each model's mean energy of this pair at $k_z=0$ for $[100]$ as the reference.
\textbf{d}, Full-basis to SZP ratios for matrix dimension $N_{\mathrm D}$, non-zero entries $N_{\mathrm{nz}}$, overlap conditioning factor $\sqrt{\kappa(S)}$, spectral width $W$ and estimated KPM cost $\widehat C_{\mathrm{KPM}}\propto N_{\mathrm{nz}}\sqrt{\kappa(S)}\,W$ ($136$--$530\times$). The quadratic estimate $N_{\mathrm{nz}}\propto n_{\mathrm{orb}}^2$ compares local basis size $n_{\mathrm{orb}}$ at fixed atomic geometry and connectivity. Both CrSBr calculations omit SOC.
\textbf{e}, Density of states (DOS, $\mathrm{states\,eV^{-1}\,atom^{-1}}$) for a $1{,}024$-atom CrI$_3$ spin spiral. Top, KPM with direct sparse Cholesky factorization and $8$ or $64$ random probes (p) compared with the Jackson-broadened TZDP cDFT reference from exact diagonalization. At $M=570$, TZDP misses the spectral peaks resolved by SZP. Bottom, relative $L_2$ error against this reference over $[-1,1]\,\mathrm{eV}$ versus double-precision single-GPU recurrence time at matched Fermi-level resolution ($\sim98\,\mathrm{meV}$, TZDP $M=5{,}572$, SZP $M=570$). SZP accelerates the recurrence by $26.4\times$ ($8$ probes) to $30.7\times$ ($64$ probes) with sparse factorization and by $459\times$ with the matrix-free polynomial solver ($8$ probes).
\textbf{f}, Total GPU compute time $N_{\mathrm{GPU}}t$ for $\widetilde H_\theta$ inference and normalized KPM recurrence across $10^3$--$10^6$-atom MnTe supercells (top). Recurrence times are normalized to $M=512$ moments and $8$ probes by multiplying measured GPU time by $(512\times 8)/(M N_{\mathrm p})$; the two largest systems were measured with $M=128$ moments and $N_{\mathrm p}=4$ probes, and the annotated four-GPU wall times ($4.5\,\mathrm{min}$ for $\widetilde H_\theta$ and $9.3\,\mathrm{min}$ end-to-end DOS at $10^6$ atoms) report actual execution. Bottom, per-GPU peak memory for single-GPU partitioned $\widetilde H_\theta$ inference (including matrix export at $10^3$--$10^4$ atoms) versus the full memory-resident pipeline ($1\,\mathrm{GPU}$ up to $10^5$ atoms, $4\,\mathrm{GPUs}$ at $10^6$ atoms).}
\label{fig:benchmarks}
\end{figure*}

Trained on 779, 720 and 727 configurations of CrI$_3$, CrSBr and MnTe, respectively ($32$-atom CrI$_3$ and MnTe; $48$-atom CrSBr; Supplementary Tables~S4--S6), DeePTB-Spin predicts all four Pauli sectors to sub-millielectronvolt matrix mean absolute error (MAE) across $453$ held-out test cells ($0.28$--$0.79\,\mathrm{meV}$ on $A_0$, $0.06$--$0.30\,\mathrm{meV}$ on $\bvec A$, $0.048$--$0.056\,\mathrm{meV}$ on $\bvec B$ and $0.014$--$0.025\,\mathrm{meV}$ on $B_0$; Fig.~\ref{fig:benchmarks}a and Supplementary Table~S7). Evaluated directly against full-basis DZP/TZDP cDFT eigenvalues and occupied-state Mulliken moments, frontier-band MAEs over $[-2,2]\,\mathrm{eV}$ reach $1.42$, $2.36$ and $2.68\,\mathrm{meV}$ for CrI$_3$, CrSBr and MnTe, respectively, compared with $0.23$--$0.32\,\mathrm{meV}$ from SZP downfolding alone, with atomic moment MAEs of $0.81$--$2.54\,\mathrm{m}\mu_{\mathrm B}$ (Fig.~\ref{fig:benchmarks}a, Extended Data Table~\ref{edtab:heldout} and Supplementary Table~S8).

We tested the transformation laws of all three models across $60$ joint lattice--spin rotations and $10$ time-reversal pairs, confirming exact equivariance to numerical roundoff with mean absolute band shifts of $2.7\times10^{-12}$--$5.2\times10^{-12}\,\mathrm{meV}$ (Supplementary Table~S10). Under $60$ independent global spin rotations at fixed lattice geometry, nonrelativistic MnTe ($\eta_{\mathrm{SOC}}=0$) remains invariant to the same numerical precision, whereas SOC-enabled CrI$_3$ and CrSBr ($\eta_{\mathrm{SOC}}=1$) exhibit mean absolute band shifts of $8.74$ and $2.87\,\mathrm{meV}$. These shifts quantify the models' predicted orientation dependence; assessing their accuracy as differential SOC responses would require paired cDFT calculations at fixed geometry.

To isolate the physical consequence of enforcing independent spin-space symmetry rather than learning it approximately through data, we compared DeePTB-Spin in nonrelativistic MnTe with two joint-rotation networks matched in parameter count to within $0.16\%$ and trained for the same number of updates without and with eightfold Haar spin-rotation augmentation (Joint O(3) and Joint $+8\times$). Eightfold spin-rotation augmentation gives the lowest band MAE on the unrotated $128$-atom domain wall ($1.53\,\mathrm{meV}$, versus $1.90$ and $1.96\,\mathrm{meV}$ for DeePTB-Spin and Joint O(3); Extended Data Fig.~\ref{edfig:spin-equivariance}a and Supplementary Table~S11), yet substantial symmetry violations persist (Extended Data Fig.~\ref{edfig:spin-equivariance}b and Supplementary Table~S12). Rotating the bulk N\'eel vector from $[001]$ to $[100]$ changes the occupied eigenvalue sum by $-14.33$ and $-1.45\,\mathrm{meV}$ per formula unit in Joint O(3) and Joint $+8\times$, respectively. For $\hat{\bvec n}\parallel[001]$, these models also produce spurious splittings of $2.45$ and $1.03\,\mathrm{meV}$ at the symmetry-protected $k_z=0$ crossing, where the split states acquire transverse spin expectation values of approximately $0.30$ (the single-state value at an exact degeneracy depends on the chosen eigenbasis). DeePTB-Spin preserves both the occupied eigenvalue sum and nodal degeneracies identically to machine precision (Fig.~\ref{fig:benchmarks}b,c and Extended Data Fig.~\ref{edfig:spin-equivariance}c,d).

The consequences of rotational inconsistency become even more pronounced across broad mesoscopic domain walls. Without SOC, an $ab$-plane wall and an $ac$-plane wall of identical width $w$ are related by a global $90^\circ$ spin rotation and must therefore exhibit identical core local density of states (LDOS) responses. Yet for Joint $+8\times$, the root-mean-square (RMS) difference between these two responses reaches $117\%$ and $758\%$ of the model's own $ab$-plane response at $w=20$ and $70\,\mathrm{nm}$, respectively (Extended Data Fig.~\ref{edfig:spin-equivariance}e,f and Supplementary Section~S4.1). The corresponding discrepancies for DeePTB-Spin are $0.40\%$ and $0.06\%$, including stochastic KPM uncertainty. Thus, small orientation-dependent errors can obscure the diminishing electronic response of broad domain walls.

SZP valence projection reduces matrix non-zeros $N_{\mathrm{nz}}$ by $2.3$--$4.0\times$, spectral widths $W$ by $12.3$--$17.7\times$ ($258$--$445\,\mathrm{eV}$ down to $21$--$25\,\mathrm{eV}$) and overlap condition numbers $\kappa(S)$ (where $S$ denotes the overlap of the basis under consideration) by $10.0$--$65.2\times$, yielding estimated KPM work reductions of $136$--$530\times$ (Fig.~\ref{fig:benchmarks}d, Extended Data Fig.~\ref{edfig:scaling}a and Supplementary Table~S14). On a $1{,}024$-atom CrI$_3$ spin spiral at matched Fermi-level Jackson resolution ($\sim 98\,\mathrm{meV}$; TZDP $M=5{,}572$ versus SZP $M=570$), SZP accelerates double-precision single-GPU KPM recurrence by $26.4\times$ ($8$ probes) to $30.7\times$ ($64$ probes; $12.3$--$23.2\times$ total wall time) with direct sparse Cholesky factorization, and by $459\times$ ($288$--$325\times$ total wall time) with the matrix-free polynomial $S^{-1/2}$ solver (Fig.~\ref{fig:benchmarks}e and Supplementary Section~S5). Together with partitioned Hamiltonian inference and memory-resident sparse KPM, this compact representation achieves approximately linear growth in normalized computational cost from $10^3$ to $10^6$ atoms (Fig.~\ref{fig:benchmarks}f, Extended Data Fig.~\ref{edfig:scaling}b,c and Supplementary Table~S15): on four GPUs, a $1{,}000{,}000$-atom ($1.8\times 10^7$ spinor-orbital) bulk MnTe supercell requires $4.5\,\mathrm{min}$ for Hamiltonian inference and $9.3\,\mathrm{min}$ from launch to density-of-states (DOS) output ($M=128$, $4$ probes; hardware specifications and separate compute budgets in Methods and Supplementary Table~S16).

\subsection{Noncollinear electronic structure in monolayer \texorpdfstring{CrI$_3$}{CrI3}}\label{sec:cri3}

\begin{figure*}[tp]
\centering
\includegraphics[width=\linewidth]{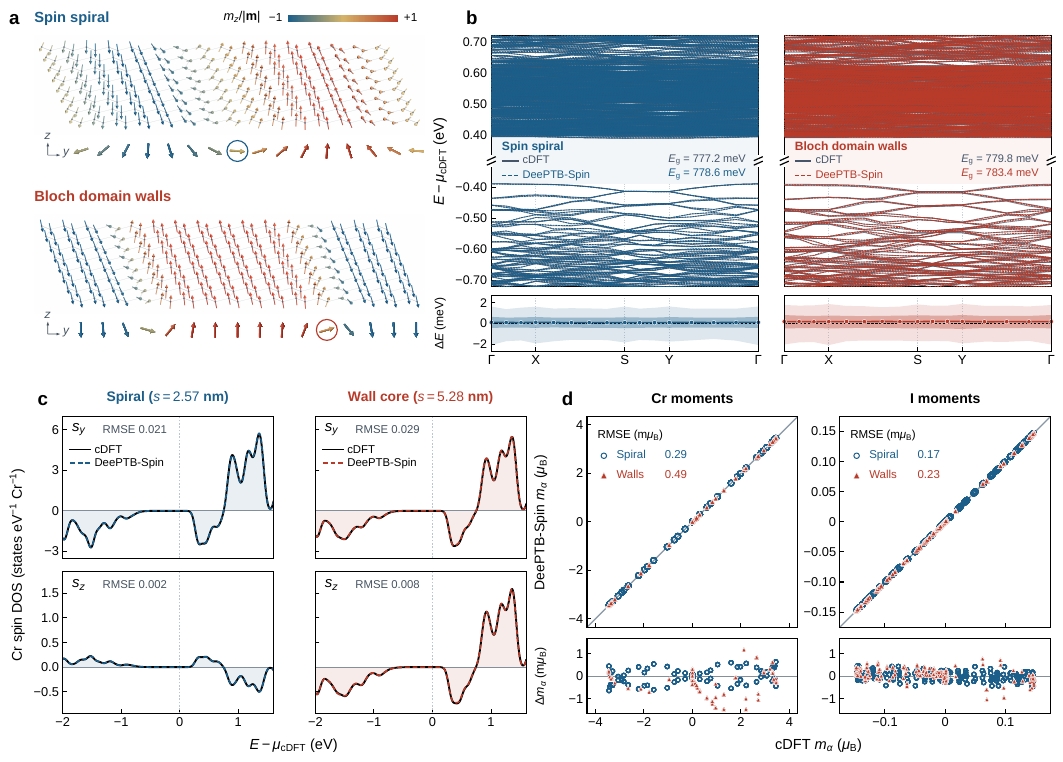}
\caption{\textbf{Transfer from 32-atom training cells to 1,024-atom noncollinear spin textures in monolayer CrI$_3$.}
\textbf{a}, Prescribed Cr moments in a $360^\circ$ spin spiral and a periodic pair of $180^\circ$ Bloch walls. Each supercell contains 256 Cr and 768 I atoms. Only the Cr sites are shown. The arrows below each view show the $yz$ projections along the front row. Circles mark one site from each of the two constant-phase rows analysed in \textbf{c}.
\textbf{b}, Band structures including SOC along the 16-point $\Gamma$--X--S--Y--$\Gamma$ path for the spiral (left) and walls (right), comparing full-basis cDFT (solid lines) with DeePTB-Spin predictions (dashed lines) relative to the same cDFT chemical potential with no fitted shift. The broken axes omit $|E-\mu_{\mathrm{cDFT}}|<0.315\,\mathrm{eV}$ and use the same energy scale above and below the gap. The strips below each dispersion show the median signed band error at each wave vector, with dark and light shading indicating the 25th--75th and 5th--95th percentiles over $[-2,2]\,\mathrm{eV}$ and the dashed horizontal line marking zero error. Over $\pm 2\,\mathrm{eV}$, band MAEs are $0.71\,\mathrm{meV}$ for the spiral ($52{,}605$ comparisons; RMSE $1.01\,\mathrm{meV}$) and $0.82\,\mathrm{meV}$ for the walls ($52{,}659$ comparisons; RMSE $1.09\,\mathrm{meV}$).
\textbf{c}, Spin-projected densities of states averaged over eight Cr sites at each indicated position $s=x+y/\sqrt{3}$. The root-mean-square errors (RMSEs) span the plotted energy range.
\textbf{d}, Predicted and reference Cartesian magnetic moment components for Cr and I on separate scales. The diagonal denotes equality. The lower plots show model minus cDFT residuals. Across all atoms, the component RMSE is $0.21\,\mathrm{m}\mu_{\mathrm B}$ for the spiral and $0.31\,\mathrm{m}\mu_{\mathrm B}$ for the walls.}
\label{fig:cri3-val1024}
\end{figure*}

In monolayer CrI$_3$, heavy iodine ligands generate strong relativistic SOC that locks exchange-split frontier states to local magnetic orientations~\cite{Huang2017MonolayerCrI3,Lado2017CrI3}. Trained solely on $32$-atom cells, DeePTB-Spin reproduces full-basis TZDP cDFT band structures across two $1{,}024$-atom noncollinear supercells at equilibrium lattice geometry with zero fitted energy shift, achieving $[-2,2]\,\mathrm{eV}$ band MAEs of $0.71\,\mathrm{meV}$ for a $360^\circ$ spin spiral and $0.82\,\mathrm{meV}$ for periodic $180^\circ$ Bloch walls (root-mean-square errors, RMSEs, of $1.01$ and $1.09\,\mathrm{meV}$; Fig.~\ref{fig:cri3-val1024}a,b). Beyond eigenvalues, the predicted eigenstates accurately reproduce row-resolved local Cr spin-projected DOS across rotating spin phases (Fig.~\ref{fig:cri3-val1024}c). Occupied-state Mulliken moments are recovered simultaneously on Cr ($\sim 3.46\,\mu_{\mathrm B}$) and I ligands with zero prescribed input moment ($\sim 0.15\,\mu_{\mathrm B}$ induced polarization), yielding all-atom Cartesian component RMSEs of $0.21$ and $0.31\,\mathrm{m}\mu_{\mathrm B}$ for the spiral and walls, respectively (Fig.~\ref{fig:cri3-val1024}d). On two $128$-atom thermally disordered configurations at $45$ and $120\,\mathrm{K}$, full-path band MAEs against cDFT remain $1.01$ and $2.27\,\mathrm{meV}$, respectively (Supplementary Table~S9). The smaller band errors on the two equilibrium supercells are consistent with their more restricted set of local environments compared with the structurally and magnetically diverse small-cell test set; because the benchmarks also differ in wavevector sampling and energy alignment, they do not establish a systematic decrease in error with system size.

At finite temperature, thermal spin disorder and lattice vibrations act through distinct channels across $1{,}152$-atom Monte Carlo (MC) spin ensembles, where the classical spin model exhibits a finite-size susceptibility maximum near $T_\chi^{\mathrm{MC}}\approx 65\,\mathrm{K}$ (Extended Data Fig.~\ref{edfig:cri3-thermal-spectra}a--c, Supplementary Section~S6.1 and Supplementary Table~S17). We additionally evaluated the electronic spectra at $45$ and $120\,\mathrm{K}$ in a $4{,}608$-atom supercell. At $120\,\mathrm{K}$, the integrated absolute Cr spin spectral weight retains $83.9\%$ of its ordered-state value along the instantaneous local spin directions, compared with $7.7\%$ along the laboratory $z$ axis ($84.3\%$ and $4.2\%$ in the $4{,}608$-atom cell); within this fixed-length spin ensemble, substantial local electronic spin polarization therefore survives the loss of long-range orientational order. Pairing MC spin configurations with molecular-dynamics lattice displacements at $120\,\mathrm{K}$ further reveals competing shifts of the broadened $\Gamma$-point conduction peak ($M=512$, nominal central resolution $\sim 107\,\mathrm{meV}$): relative to $0.36\,\mathrm{eV}$ at $0\,\mathrm{K}$, spin disorder alone shifts the peak upward to $0.43\,\mathrm{eV}$ ($+70\,\mathrm{meV}$) whereas lattice vibrations alone shift it downward to $0.32\,\mathrm{eV}$ ($-40\,\mathrm{meV}$), partially cancelling to $0.39\,\mathrm{eV}$ ($+30\,\mathrm{meV}$) when both perturbations act together (Extended Data Fig.~\ref{edfig:cri3-thermal-spectra}d). Increasing the expansion to $1{,}024$ moments yields a smaller spin-only peak shift of $+40\,\mathrm{meV}$, confirming the direction of the shift while indicating its resolution dependence.

\subsection{Stacking and spin alignment control the band edges of twisted CrSBr}\label{sec:crsbr}

\begin{figure*}[tp]
\centering
\includegraphics[width=\linewidth]{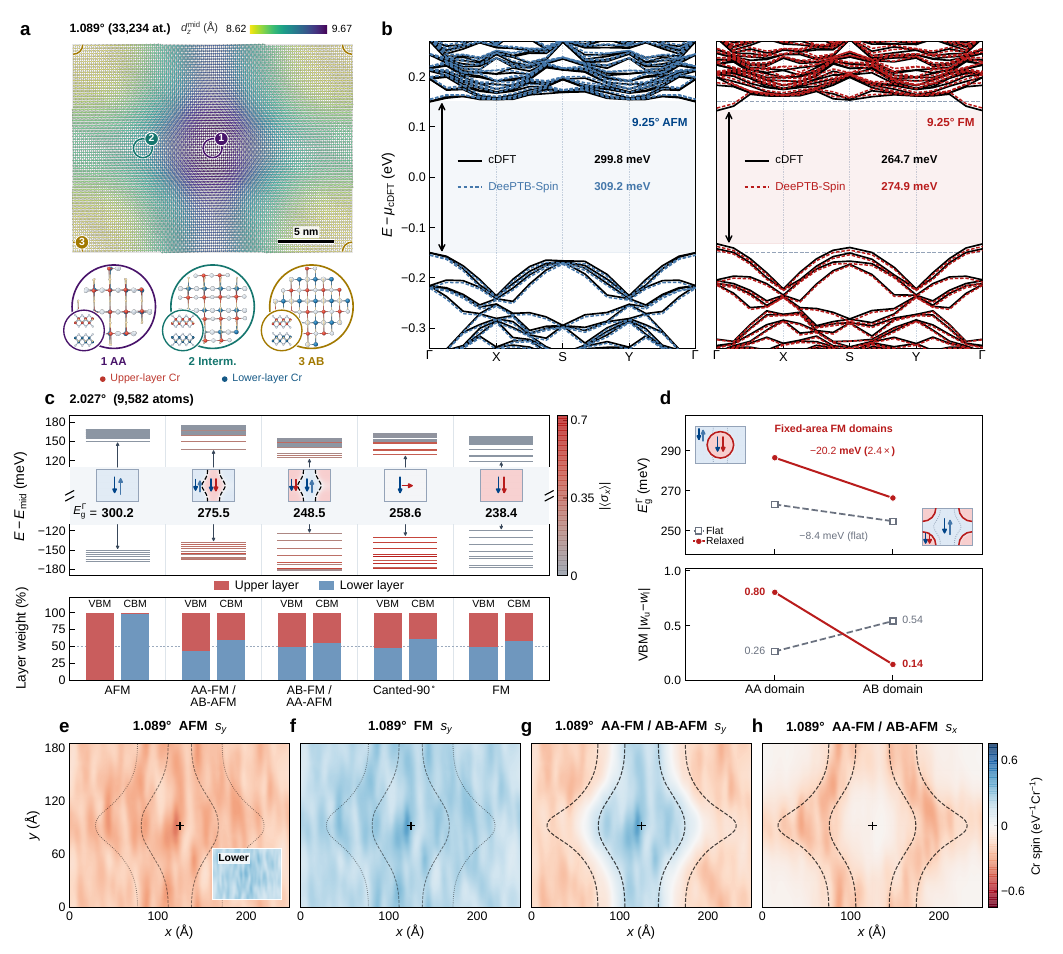}
\caption{\textbf{Stacking and magnetic order control band-edge states in twisted bilayer CrSBr.}
\textbf{a}, Relaxed $1.089^\circ$ bilayer ($33{,}234$ atoms) coloured by the separation of the Cr midplanes. Large circles show top views of the interface-facing atomic planes at AA, intermediate and AB stacking. Small circles show side views along $y$ of a narrower cut centred at each of the same three positions. The side views include both Cr subplanes in each layer and their local ligands. Red and blue mark upper- and lower-layer Cr atoms, respectively. Br atoms are silver and S atoms pale gold.
\textbf{b}, Full-basis cDFT and DeePTB-Spin bands at $9.25^\circ$ ($924$ atoms; $\pm 2\,\mathrm{eV}$ band MAEs of $3.07$ and $2.94\,\mathrm{meV}$, RMSEs of $3.90$ and $3.64\,\mathrm{meV}$ for AFM and FM, respectively). The AFM-to-FM sampled path-gap reduction is $35.1\,\mathrm{meV}$ in cDFT and $34.3\,\mathrm{meV}$ in DeePTB-Spin.
\textbf{c}, Upper panel, 32 $\Gamma$-point levels per imposed spin configuration on the relaxed $2.027^\circ$ bilayer (9,582 atoms). Each configuration uses the midpoint of its own $\Gamma$-point gap as the energy zero, $E_{\mathrm{mid}}=(E_{\mathrm{VBM}}^\Gamma+E_{\mathrm{CBM}}^\Gamma)/2$. Colour gives $|\langle\sigma_x\rangle|$. The numbers at the axis break give the $\Gamma$-point gaps in meV. Both energy windows share the same scale. Lower panel, upper- and lower-layer weights of the valence-band maximum (VBM) and conduction-band minimum (CBM) at $\Gamma$. The two complementary domain patterns have different FM area fractions.
\textbf{d}, To control for domain area, we translate a circular FM domain of fixed radius on the same $2.027^\circ$ lattice. Moving its centre from AA to AB reduces the $\Gamma$ gap by $20.2$\,meV on the relaxed lattice and $8.4$\,meV at uniform layer spacing. The VBM layer weight imbalance changes in opposite directions.
\textbf{e--h}, Upper-layer Cr spin spectral weight ($\mathrm{states\,eV^{-1}\,Cr^{-1}}$) for the cell in \textbf{a}, using a normalized Gaussian energy filter centred at $E_{\rm F}+0.155$\,eV ($\sigma=0.05$\,eV) and smoothed with a periodic Gaussian ($\sigma=2.8$\,\AA) for display only. The same colour scale applies throughout. \textbf{e,f}, Collinear AFM and FM $s_y$, with the lower AFM layer inset in \textbf{e}. Contours mark spacings of $9.00$ and $9.35$\,\AA. \textbf{g,h}, Longitudinal $s_y$ and transverse $s_x$ for the same imposed AA-FM/AB-AFM texture. Dashed contours bound the wall region, where the normalized spacing $u$ lies between 0.35 and 0.65. Crosses mark the AA centre.}
\label{fig:crsbr-moire}
\end{figure*}

In twisted bilayer CrSBr, easy-$b$-axis spin polarization couples interlayer hybridization strongly to the relative angle between layer moments, driving giant magnetoresistance, optical shifts and multistep switching~\cite{Telford2020CrSBr,Lee2021CrSBr,Wilson2021CrSBr,BoixConstant2024CrSBr}. At small twist angles ($\theta\lesssim 2^\circ$), magneto-moir\'e domains~\cite{Song2021MoireCrI3,Li2025MagnetoMoire} intertwine spatial spin alignment with stacking registry and lattice corrugation at scales beyond direct cDFT~\cite{Song2024TwistCrSBr}. Benchmarking first against full-basis cDFT on a relaxed $9.25^\circ$ bilayer ($924$ atoms), DeePTB-Spin achieves full-path band MAEs of $3.07$ and $2.94\,\mathrm{meV}$ (RMSEs of $3.90$ and $3.64\,\mathrm{meV}$) for interlayer antiferromagnetic (AFM) and ferromagnetic (FM) alignment, reproducing the AFM-to-FM path-gap narrowing ($-35.1\,\mathrm{meV}$ in cDFT versus $-34.3\,\mathrm{meV}$ in DeePTB-Spin; Fig.~\ref{fig:crsbr-moire}b and Supplementary Table~S9) together with layer-resolved spin spectra and atomic moments (Extended Data Fig.~\ref{edfig:crsbr-val924}a--c).

In the relaxed $1.089^\circ$ moir\'e supercell ($33{,}234$ atoms), out-of-plane relaxation modulates the Cr-midplane spacing from $8.62$\,\AA\ near AB to $9.67$\,\AA\ near AA (Fig.~\ref{fig:crsbr-moire}a and Supplementary Table~S18). To examine how magnetic texture redistributes band-edge states between layers, we compare five prescribed configurations on the relaxed $2.027^\circ$ lattice ($9{,}582$ atoms; Fig.~\ref{fig:crsbr-moire}c and Supplementary Table~S19). In collinear AFM, interlayer hybridization is strongly suppressed across the frontier spectrum: none of the $32$ $\Gamma$-point states has an upper- and lower-layer weight imbalance $|w_{\mathrm u}-w_{\mathrm l}|<0.5$, the continuous hybridization $\mathcal H_{8+8}=\langle 1-|w_{\mathrm u}-w_{\mathrm l}|\rangle$ averaged over the symmetric $16$-state frontier subspace ($8$ highest valence and $8$ lowest conduction states) is only $0.015$, and the valence-band maximum (VBM) and conduction-band minimum (CBM) reside predominantly on opposite layers. Introducing noncollinear FM domains (AA-FM/AB-AFM or AB-FM/AA-AFM), uniform $90^\circ$ canting or collinear FM alignment activates substantial interlayer mixing ($\mathcal H_{8+8}=0.564$--$0.670$, with $12/32$--$15/32$ mixed states) and reduces the $\Gamma$-point gap from $300.2\,\mathrm{meV}$ in AFM to $275.5$, $248.5$, $258.6$ and $238.4\,\mathrm{meV}$, respectively.

Because the complementary AA-FM and AB-FM domain textures differ in FM area fraction, we assess how corrugation modifies the registry dependence at approximately fixed FM area by translating a circular FM domain of fixed radius from AA to AB on the $2.027^\circ$ lattice (Fig.~\ref{fig:crsbr-moire}d and Supplementary Section~S6.2). Moving the FM patch from AA to AB narrows the $\Gamma$-point gap by $20.2\,\mathrm{meV}$ ($286.5\to 266.3\,\mathrm{meV}$) on the relaxed corrugated lattice compared with $8.4\,\mathrm{meV}$ ($263.1\to 254.7\,\mathrm{meV}$) at uniform interlayer spacing, corresponding to a $2.4$-fold amplification by out-of-plane corrugation. Concurrently, corrugation reverses the AA-versus-AB contrast in both VBM layer polarization ($|w_{\mathrm u}-w_{\mathrm l}|: 0.804\to 0.144$ relaxed versus $0.263\to 0.541$ flat) and mixed-state count ($6/32\to 9/32$ relaxed versus $7/32\to 5/32$ flat).

At $1.089^\circ$ ($33{,}234$ atoms), real-space KPM imaging in the $E_{\mathrm F}+0.155\,\mathrm{eV}$ conduction-edge window resolves domain-selective reversal of upper-layer $s_y$ together with transverse $s_x$ localized along the moir\'e domain wall in AA-FM/AB-AFM (Fig.~\ref{fig:crsbr-moire}e--h), while layer-resolved spin DOS profiles remain consistent across twist angles (Extended Data Fig.~\ref{edfig:crsbr-val924}d--f). Projecting the uniformly canted reference onto the local interlayer spin angle accounts for $R^2=0.9981$ of the $1.089^\circ$ $s_x$ map, with the RMS residual decreasing by $1.88\times$ from $2.027^\circ$ ($\mathrm{RMSE}=6.3\times 10^{-3}\,\mathrm{states\,eV^{-1}\,Cr^{-1}}$) to $1.089^\circ$ ($\mathrm{RMSE}=3.4\times 10^{-3}\,\mathrm{states\,eV^{-1}\,Cr^{-1}}$) as the moir\'e period increases by a factor of $1.87$ (Extended Data Fig.~\ref{edfig:crsbr-val924}g--i).

\subsection{From domain-wall validation to million-atom spin spectra in MnTe}\label{sec:mnte-wall}

\begin{figure*}[tp]
\centering
\includegraphics[width=0.96\linewidth]{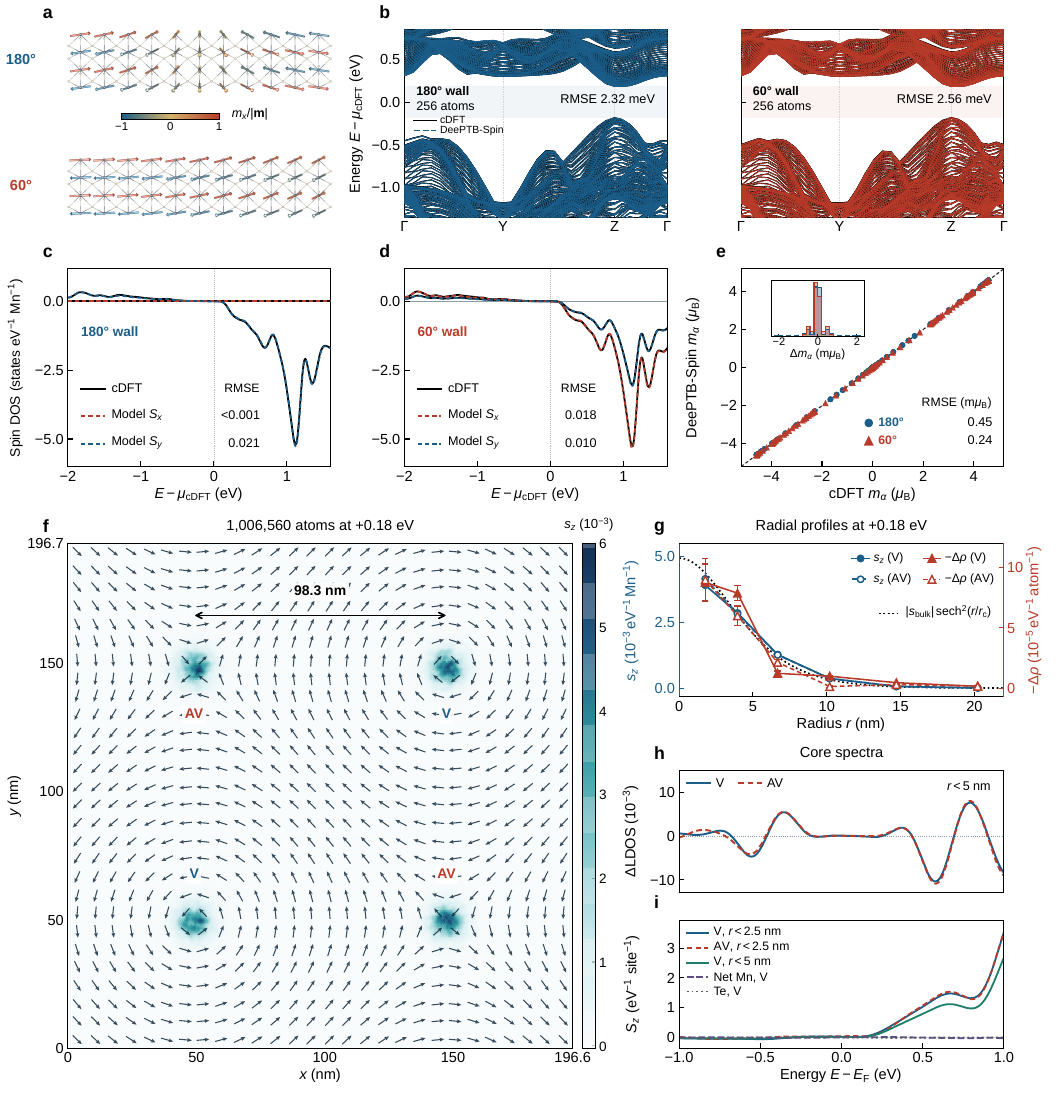}
\caption{\textbf{MnTe domain-wall validation and million-atom meron spectra.}
\textbf{a}, Prescribed Mn moments at $180^\circ$ and $60^\circ$ walls of wall-normal width $4\,\mathrm{nm}$, coloured by $m_x/|\mathbf m|$.
\textbf{b}, Full-basis cDFT and predicted bands without fitted shifts. MAEs (RMSEs) over $\pm2\,\mathrm{eV}$ are 1.89 (2.32) and 2.11 (2.56) meV, respectively.
\textbf{c,d}, Spin DOS on seven central $\mathrm{Mn_A}$ sites for $180^\circ$ and $60^\circ$ walls. RMSEs span 361 energies from $-2$ to $+1.6\,\mathrm{eV}$.
\textbf{e}, Cartesian atomic moments and residuals (inset).
\textbf{f}, Staggered Mn spin spectral weight $(\mathbf s_{\rm A}-\mathbf s_{\rm B})/2$ at $E_{\rm F}+0.18\,\mathrm{eV}$ ($\sigma=0.05\,\mathrm{eV}$). Colour gives $s_z$ ($10^{-3}\,\mathrm{states\,eV^{-1}\,Mn^{-1}}$) and arrows show $(s_x,s_y)/|\mathbf s|$.
\textbf{g}, Radial profiles of $s_z$ ($10^{-3}\,\mathrm{states\,eV^{-1}\,Mn^{-1}}$) and charge spectral-weight loss $-\Delta\rho$ ($10^{-5}\,\mathrm{states\,eV^{-1}\,atom^{-1}}$) relative to uniform MnTe around vortices (V) and antivortices (AV). Error bars on the charge response show the within-annulus standard deviation of the paired cell-resolved differences divided by the square root of the number of cells; they describe spatial dispersion and do not quantify stochastic KPM uncertainty. The dotted line follows the imposed core profile.
\textbf{h}, Core LDOS change within 5 nm, in $10^{-3}$ states per eV per atom.
\textbf{i}, Staggered Mn spin spectra on $2.5\,\mathrm{nm}$ V and AV disks, alongside $5\,\mathrm{nm}$ V-disk staggered Mn, net Mn and Te contributions, in states per eV per site. Panels \textbf{f--i} use four paired probes at the supercell $\Gamma$ point.}
\label{fig:mnte}
\end{figure*}

Hexagonal $\alpha$-MnTe combines momentum-dependent altermagnetic spin splitting~\cite{Lee2024MnTe,Krempasky2024NodalMnTe,Osumi2024MnTe,Eshete2026AltermagnetBands} with $60^\circ$ and $180^\circ$ domain walls and vortex--antivortex textures imaged at hundred-nanometre scales~\cite{Amin2024MnTeWalls,Kravchuk2025DomainTextures}. Here we employ nonrelativistic PBE ($\eta_{\mathrm{SOC}}=0$, without Hubbard $U$) to isolate exchange- and symmetry-driven spectral responses to spatial gradients of the prescribed N\'eel field $\bvec n(\bvec r)$; this setting underestimates the bulk band gap and omits relativistic magnetic anisotropy.

Trained on $32$-atom cells, DeePTB-Spin reproduces full-basis TZDP cDFT band structures across $256$-atom supercells containing periodic pairs of domain walls with a $4\,\mathrm{nm}$ wall-normal width without fitted energy shifts, yielding $[-2,2]\,\mathrm{eV}$ band MAEs of $1.89\,\mathrm{meV}$ for $180^\circ$ walls and $2.11\,\mathrm{meV}$ for $60^\circ$ walls (RMSEs of $2.32$ and $2.56\,\mathrm{meV}$; Fig.~\ref{fig:mnte}a,b and Supplementary Table~S9). Across the seven central $\mathrm{Mn_A}$ sites, symmetry cancels net $S_x$ across the $180^\circ$ rotation while keeping both $S_x$ and $S_y$ finite across the $60^\circ$ wall; DeePTB-Spin reproduces the $\mathrm{Mn_A}$ spin-projected DOS profiles for both walls as well as all $768$ Cartesian moment components per $256$-atom supercell ($1{,}536$ combined) to RMSEs of $0.45$ and $0.24\,\mathrm{m}\mu_{\mathrm B}$ (Fig.~\ref{fig:mnte}c--e). Across six $32$-atom MnTe controls, including four noncoplanar chiral textures, subtracting the converged cDFT constraint potential $V_{\mathrm{pen}}$ at fixed electronic density changes the frontier bands by at most $0.49\,\mathrm{meV}$ in mean absolute error (Supplementary Section~S4.2 and Supplementary Table~S13).

In uniform MnTe, symmetry-protected degeneracies on the $k_z=0$ and $0.5$ nodal planes coexist with altermagnetic valence splittings up to $283$ and $409\,\mathrm{meV}$ along off-nodal paths (Extended Data Fig.~\ref{edfig:mnte-walls}a,b). Scanning straight walls across $w=2$--$120\,\mathrm{nm}$ ($116$--$6{,}828$ atoms; Extended Data Fig.~\ref{edfig:mnte-walls}c--h and Supplementary Table~S18) shows that the electronic staggered spin spectrum tracks the local N\'eel vector $\bvec n(\bvec r)$ adiabatically as $w$ increases. For $w\ge 10\,\mathrm{nm}$, the peak core LDOS perturbation $\Delta\rho_{\mathrm{core}}$ scales approximately as $w^{-1.93}$ ($180^\circ$ wall) and $w^{-1.98}$ ($60^\circ$ wall), while integration across a wall reduces the exponents to approximately $-1$; the $180^\circ/60^\circ$ core-response ratio reaches $8.97$ at $70\,\mathrm{nm}$, close to the quadratic prediction of $(\Delta\theta_{180^\circ}/\Delta\theta_{60^\circ})^2=9$.

To clarify how two-dimensional vortex-core geometry shapes electronic observables, we compare singular planar vortices, smooth out-of-plane merons ($r_{\mathrm c}=2.5\,\mathrm{nm}$) and a zero-winding polar-tilt control in $67{,}200$-atom supercells (Extended Data Fig.~\ref{edfig:mnte-vav}a--h and Supplementary Section~S6.3). Within $r<1.2\,\mathrm{nm}$ of the core, singular planar vortices amplify the integrated absolute charge LDOS change $|\Delta\rho(E)|$ by $4.1$--$4.5\times$ relative to smooth merons. Within the $2.5\,\mathrm{nm}$ core disks, the meron and the zero-winding control matched in mean squared gradient ($\langle|\nabla\bvec n|^2\rangle=0.363\,\mathrm{nm}^{-2}$) yield integrated absolute LDOS changes differing by $0.04\%$ at vortices and $3.3\%$ at antivortices; their normalized spectral differences are $9.3\%$ and $14.6\%$, respectively, with paired uncertainty estimates of $8.2\%$ and $8.5\%$. Both textures also produce a $k_z$-odd unfolded spin response. At the present precision, these observables provide no conclusive evidence for an additional core response specific to meron topology.

We next considered a $196.6\times 196.7\,\mathrm{nm}^2$ MnTe supercell containing $1{,}006{,}560$ atoms ($18.12\times 10^6$ spinor orbitals), resolving a meron V--AV lattice with $r_{\mathrm c}=5\,\mathrm{nm}$ cores separated by $98.3\,\mathrm{nm}$ (Fig.~\ref{fig:mnte}f--i and Supplementary Table~S18). In the $E_{\mathrm F}+0.18\,\mathrm{eV}$ window, the electronic staggered spin spectral weight $\bvec s(\bvec r)$ tracks the imposed in-plane vortex--antivortex circulation while resolving sharp out-of-plane $s_z$ domes co-localized with charge spectral-weight depletion at all four V and AV cores (Fig.~\ref{fig:mnte}f,g). Both V and AV cores exhibit nearly identical LDOS shifts and staggered Mn spin spectra, whereas in the $5\,\mathrm{nm}$ vortex disks the peak net Mn and Te spin signals reach approximately $1.2\%$ and $0.5\%$ of the peak staggered Mn signal, respectively (Fig.~\ref{fig:mnte}h,i). Outside the cores, the shell-averaged LDOS perturbation decays as $r^{-2.07}$ (V) and $r^{-2.10}$ (AV) across $8$--$38\,\mathrm{nm}$ (Extended Data Fig.~\ref{edfig:mnte-vav}i), consistent with the $r^{-2}$ continuum $|\nabla\bvec n|^2$ envelope expected for an isolated vortex over this radial range.

\section{Discussion}\label{sec:discussion}

The MnTe comparison illustrates why conventional band errors alone are insufficient to assess neural Hamiltonians for mesoscopic magnetism. Networks with similar accuracy on a fixed spin texture can predict substantially different responses to a global spin rotation, and this discrepancy becomes increasingly consequential for broad walls whose electronic perturbation decreases approximately as the inverse square of their width. Enforcing exact $\mathrm E(3)_{\mathrm{space}}\times\mathrm{SO}(3)_{\mathrm{spin}}\times\{I,\mathcal T\}$ equivariance for the nonrelativistic branch while isolating relativistic SOC in a joint-equivariant correction preserves the required nonrelativistic invariance without sacrificing millielectronvolt fidelity. In parallel, projecting diffuse multi-zeta operators onto a well-conditioned SZP valence basis reduces spectral widths by factors of $12.3$--$17.7$ and overlap condition numbers by approximately $10$--$65$, lowering the cost of linear-scaling polynomial solvers so that neural Hamiltonians can be combined with machine-learned interatomic potentials from $10^3$ to $10^6$ atoms.

Across the three material regimes, this framework resolves physical mechanisms spanning atomic to mesoscopic scales: persistent local electronic spin polarization and competing spin--lattice conduction-edge shifts in thermally disordered CrI$_3$; the $2.4$-fold amplification of registry-dependent $\Gamma$-point gap modulation and reversal of AA-versus-AB valence-edge layer polarization and frontier-state mixing driven by moir\'e corrugation in twisted CrSBr; and the crossover from atomic-scale domain-wall breakdown to continuum $|\nabla\bvec n|^2$ scaling across $70$--$120\,\mathrm{nm}$ straight walls and hundred-nanometre meron lattices in altermagnetic MnTe, where matched controls test the extent to which local spectral observables distinguish merons from non-winding spin textures.

Three limitations define the present scope. First, the predictions inherit the approximations of the underlying semi-local PBE cDFT references; in MnTe, omitting SOC and Hubbard $U$ corrections isolates nonrelativistic exchange effects but limits quantitative comparisons with experimental band gaps and magnetocrystalline anisotropies. Second, the present calculations evaluate electronic structure conditionally on prescribed spin textures or independently sampled spin and lattice ensembles without self-consistent electronic feedback. Extending training references to correlated functionals and paired fixed-lattice spin-rotation cDFT benchmarks, and coupling neural Hamiltonians with longitudinal moment fluctuations and thermodynamic spin--lattice dynamics, will allow these regimes to be tested directly. Finally, scaling from material-specific models to multi-element magnetic pretraining, and combining compact million-atom Hamiltonians with linear-scaling quantum transport and optical conductivity solvers, offers a practical route toward \emph{ab initio}-derived simulations of spintronic and altermagnetic devices.

\section{Methods}\label{sec:methods}

\subsection{Spinor block representation and compact SZP reduction}\label{sec:downfold}

In the single-particle spin basis $(\uparrow,\downarrow)$, each real-space Hamiltonian block $H_{ij}(\bvec L)$ connecting atom $i$ to atom $j$ across lattice translation $\bvec L$ expands uniquely in the four-channel Pauli basis as
\begin{equation}
\begin{aligned}
H_{ij}(\bvec L) &= \bigl[A_{0,ij}(\bvec L)+\mathrm i\,B_{0,ij}(\bvec L)\bigr]\otimes I_2\\
&\quad + \sum_{\alpha\in\{x,y,z\}} \bigl[A_{\alpha,ij}(\bvec L)+\mathrm i\,B_{\alpha,ij}(\bvec L)\bigr]\otimes\sigma_\alpha ,
\end{aligned}
\label{eq:pauli}
\end{equation}
with real atomic-orbital matrices $(A_{0,ij},B_{0,ij},A_{\alpha,ij},B_{\alpha,ij})$ matching equation~\eqref{eq:split}. Operator Hermiticity relates reciprocal directed bonds through $H_{ji}(-\bvec L)=H_{ij}(\bvec L)^\dagger$ without requiring individual directed blocks to be Hermitian. Under time reversal $\Theta=(I_{\mathrm{orb}}\otimes\mathrm i\sigma_y)K$ in the real orbital gauge, reversing all local moments assigns $(+,-,-,+)$ parities to $(A_{0,ij},B_{0,ij},A_{\alpha,ij},B_{\alpha,ij})$, while spatial operations $Q\in\mathrm O(3)_{\mathrm{space}}$ and spin rotations $P\in\mathrm{SO}(3)_{\mathrm{spin}}$ act on the nonrelativistic and joint relativistic branches according to equation~\eqref{eq:symmetry} (with $\tilde Q=(\det Q)Q$; Supplementary Section~S1 and Supplementary Table~S1).

To remove the high-energy virtual states and ill-conditioned overlap matrices of standard multi-zeta cDFT bases, each element is contracted from its reference DZP or TZDP numerical atomic-orbital basis onto a compact SZP valence basis defined on the same real-space neighbour graph $\mathcal E_H$. For each species, a configuration-independent real radial contraction matrix $B_i$ retains one radial shell per active valence angular-momentum channel ($1s1p1d$, giving $9$ spatial or $18$ spinor orbitals per atom) directly from the atomic valence functions. The contracted two-centre overlap blocks follow analytically as
\begin{equation}
\tilde S_{ij}(\bvec L) = B_i^{\mathsf T} S_{ij}^{\mathrm{AO}}(\bvec L) B_j ,
\label{eq:compact-s}
\end{equation}
defining the spinor metric $\tilde S\otimes I_2$ without empirical fitting; strict positive-definiteness of $\tilde S(\bvec k)$ is verified for every configuration. Radial support was defined consistently between training and inference by trimming exact-zero radial tails beyond the physical cutoff radius so that the analytical overlap and neighbour graph remain identical.

Given full-basis cDFT spinor eigenstates $C_{\mathrm{win}}(\bvec k)$ spanning the target frontier energy window, we form metric-orthonormalized SZP frames at each wavevector $\bvec k$,
\begin{equation}
\begin{aligned}
X &= \bigl[(B^{\mathsf T} S^{\mathrm{AO}} B)\otimes I_2\bigr]^{-1}\bigl[(B^{\mathsf T} S^{\mathrm{AO}})\otimes I_2\bigr] C_{\mathrm{win}},\\
V_{\mathrm{win}} &= X\,\bigl[X^\dagger(\tilde S\otimes I_2)X\bigr]^{-1/2},
\end{aligned}
\label{eq:frame-proj}
\end{equation}
requiring the projected Gram matrix $X^\dagger(\tilde S\otimes I_2)X$ to remain strictly positive-definite without eigenvalue regularization. The orthogonal high-energy complement is completed using an energy-shifted Ritz block from the contracted anchor operator, and inverse Fourier transformation onto $\mathcal E_H$ yields the real-space gauge anchor $\tilde H_{\mathrm{frame}}$. Starting from $\tilde H_{\mathrm{frame}}$, the effective real-space SZP Hamiltonian $\tilde H$ is refined by minimizing a regularized trust-region Gauss--Newton objective under exact real-linear Reynolds projection $\Pi_{\mathcal G}$ onto the discrete magnetic symmetry group (including antiunitary elements via $\Theta$),
\begin{equation}
\min_{\tilde H = \Pi_{\mathcal G}\tilde H}\left[\mathcal J_{\mathrm{obs}}(\tilde H) + \mu\,\|\tilde H - \tilde H_{\mathrm{frame}}\|_W^2\right].
\label{eq:szp-refine}
\end{equation}
Here $\mathcal J_{\mathrm{obs}}$ evaluates generalized eigenpairs $\tilde H(\bvec k)c_n=\epsilon_n(\tilde S(\bvec k)\otimes I_2)c_n$ to match full-basis cDFT frontier eigenvalues, Mulliken spin populations, electron count and broadened Pauli spin spectra, while diagonal Pauli-sector weights $W$ and regularization $\mu$ maintain a gauge-smooth operator across structural and magnetic distortions (Supplementary Sections~S1 and~S3, and Supplementary Tables~S1 and~S4). Where symmetry permits, collinear spin-channel decoupling and irreducible Brillouin-zone reduction accelerate response evaluations without altering the variational objective, and every accepted compact operator is verified independently against raw full-basis cDFT eigenvalues and atomic spin moments.

\subsection{Spin-space equivariant graph neural network}\label{sec:network}

DeePTB-Spin predicts real-space SZP Hamiltonian blocks on directed neighbour edges $e=(i,j,\bvec L)\in\mathcal E_H$ carrying displacement $\bvec d_e\equiv\bvec r_{ij}=\bvec r_j+\bvec L-\bvec r_i$, distance $d_e=\|\bvec d_e\|$, unit bond vector $\widehat{\bvec d}_e\equiv\hat{\bvec r}_{ij}=\bvec d_e/d_e$ and smooth radial envelope $w_e^H$ (Fig.~\ref{fig:architecture}a,d). A nonmagnetic geometry encoder built on bond-frame $\mathrm{SO}(2)$ equivariant convolutions~\cite{Passaro2023} with exact $\mathrm O(3)$ reflection-parity selection first extracts structural node, edge and latent representations. Each edge embeds one-hot atomic species $(\mathbf 1(Z_i),\mathbf 1(Z_j))$ and learnable radial Bessel functions $\phi_k(d_e)=(2/r_{\mathrm{cut}})\sin(\omega_k d_e/r_{\mathrm{cut}})/d_e$ (with $r_{\mathrm{cut}}$ matching the pair-dependent AO operator support, up to $14\,\mathrm{bohr}$; Supplementary Table~S2) into initial scalar edge latents,
\begin{equation}
\begin{aligned}
\tilde a_e^{(0)} &= \mathrm{MLP}_{\mathrm{2b}}\bigl(\mathbf 1(Z_i)\|\mathbf 1(Z_j)\|\boldsymbol\phi(d_e)\bigr),\\
a_e^{(0)} &= w_e^H\,\tilde a_e^{(0)},
\end{aligned}
\label{eq:geom-scalar-init}
\end{equation}
where $\|$ denotes channel concatenation. Real spherical harmonics $Y_{\ell m}(\widehat{\bvec d}_e)$ (natural parity $p=(-1)^\ell$) then initialize equivariant edge carriers $v_e^{(0)}$ (and their normalized hidden counterparts $\tilde v_e^{(0)}$) together with aggregated node features $u_i^{(0)}$:
\begin{equation}
\begin{aligned}
v_{e,c,m}^{(0),(\ell,p)} &= w_e^H\,\bigl[\mathrm{MLP}_{\mathrm{env}}\bigl(\tilde a_e^{(0)}\bigr)\bigr]_c^{(\ell)}\,Y_{\ell m}(\widehat{\bvec d}_e),\\
u_i^{(0)} &= \operatorname{Norm}\!\Bigl(\gamma_H\sum_{e\in\mathcal E_H(i)} v_e^{(0)}\Bigr),
\end{aligned}
\label{eq:geom-tensor-init}
\end{equation}
where $\gamma_H$ is the inverse square-root mean-neighbour normalization. Across $L_H$ geometry layers ($t=0,\dots,L_H-1$), hidden edge states $\tilde v_e^{(t)}$, scalar latents $a_e^{(t)}$, node features $u_i^{(t)}$ and edge carriers $v_e^{(t)}$ are updated via bond-frame $\mathrm{SO}(2)$ convolutions $\mathcal C_e(x)=D_{e,\mathrm{out}}^{-1}\,\mathcal W_{\mathrm{SO}(2)}(a_e)\,D_{e,\mathrm{in}}\,x$ (where $D_e$ aligns spatial irreps with $\widehat{\bvec d}_e$ and $\mathcal W_{\mathrm{SO}(2)}$ enforces exact $\mathrm O(3)$ reflection-parity selection) with separable normalization and linear residuals:
\begin{widetext}
\begin{equation}
\begin{aligned}
\bigl(\tilde v_e^{(t+1)}, a_e^{(t+1)}\bigr) &= \mathcal U_{\mathrm{hid}}^{(t)}\!\bigl(u_i^{(t)},\,\tilde v_e^{(t)},\,a_e^{(t)};\,\widehat{\bvec d}_e\bigr),\\
u_i^{(t+1)} &= \mathcal U_{\mathrm{node}}^{(t)}\!\Bigl(u_i^{(t)},\,\gamma_H\sum_{e\in\mathcal E_H(i)} w_e^H\,\mathcal C_{\mathrm{node},e}^{(t)}\bigl[u_i^{(t)},\,\tilde v_e^{(t+1)}\bigr]\Bigr),\\
v_e^{(t+1)} &= \mathcal U_{\mathrm{edge}}^{(t)}\!\bigl(v_e^{(t)},\,u_i^{(t)},\,u_j^{(t)},\,\tilde v_e^{(t+1)},\,a_e^{(t+1)};\,\widehat{\bvec d}_e\bigr),
\end{aligned}
\label{eq:geom-layers}
\end{equation}
\end{widetext}
where separate linear projections of $(u_i^{(k+1)},v_e^{(k+1)})$ form the stage-wise nonmagnetic geometry features $(g_i^{(k)},g_e^{(k)})$ supplied to magnetic stage $k$, alongside stage-wise scalar edge latents $a_e^{(k+1)}$ and terminal edge latents $a_e^{\mathrm{fin}}\equiv a_e^{(L_H)}$ (full layer recurrences in Supplementary Section~S2.1).

To incorporate noncollinear magnetism under exact spin-space symmetry, magnetic message passing propagates real spin-space node tensors $n_{i,c,m,\mu}^{(k),\lambda}$ and edge tensors $f_{e,c,m,\mu}^{(k),\lambda}$ indexed by $\lambda=(\ell,p,s,\tau)$, where $(\ell,p)$ denotes spatial $\mathrm O(3)$ irreps, $s\in\{0,1\}$ labels independent $\mathrm{SO}(3)$ spin rank ($\mu=0$ for $s=0$, and real Cartesian components $\mu\in\{x,y,z\}$ for $s=1$), and $\tau=\pm 1$ denotes moment-reversal parity:
\begin{equation}
\begin{aligned}
n_{i,c,m,\mu}^{(k),\lambda} &\mapsto
\sum_{m',\mu'} D_{mm'}^{(\ell,p)}(Q)\,D_{\mu\mu'}^{(s)}(P)\,n_{i,c,m',\mu'}^{(k),\lambda},\\
\mathcal T:\; n_{i,c,m,\mu}^{(k),\lambda} &\mapsto \tau\,n_{i,c,m,\mu}^{(k),\lambda}.
\end{aligned}
\label{eq:irrep-law}
\end{equation}
Input magnetic moments specify prescribed transition-metal moment vectors of fixed nominal magnitude ($3.0\,\mu_{\mathrm B}$ on Cr and $5.0\,\mu_{\mathrm B}$ on Mn; $\bvec 0$ on ligand sites $\mathrm{I,S,Br,Te}$ with zero prescribed input moment) rescaled by $m_{\mathrm{ref}}$, $\hat{\bvec m}_i=\bvec m_i/m_{\mathrm{ref}}$, whereas output atomic magnetic moments reported in validation benchmarks are evaluated from occupied eigenstates of $\widetilde H_\theta$ via Mulliken spin populations. Learnable channel-mixing matrices $A$ seed the active stage-zero spin-space sectors as
\begin{widetext}
\begin{equation}
\begin{aligned}
n_{i,c,m,0}^{(0),(\ell,p,0,+1)} &= g_{i,c,m}^{(0),(\ell,p)} + \bigl(A_{n,0}g_i^{(0)}\bigr)_{c,m}^{(\ell,p)}\|\hat{\bvec m}_i\|^2,\\
n_{i,c,m,\mu}^{(0),(\ell,p,1,-1)} &= \bigl(A_{n,1}g_i^{(0)}\bigr)_{c,m}^{(\ell,p)}\hat m_{i,\mu},\\
f_{e,c,m,0}^{(0),(\ell,p,0,+1)} &= g_{e,c,m}^{(0),(\ell,p)} + \bigl(A_{e,0}g_e^{(0)}\bigr)_{c,m}^{(\ell,p)}(\hat{\bvec m}_i\cdot\hat{\bvec m}_j),\\
f_{e,c,m,\mu}^{(0),(\ell,p,1,+1)} &= \bigl(A_{e,\times}g_e^{(0)}\bigr)_{c,m}^{(\ell,p)}(\hat{\bvec m}_i\times\hat{\bvec m}_j)_\mu,\\
f_{e,c,m,\mu}^{(0),(\ell,p,1,-1)} &= \bigl(A_{e,1}^{(1)}g_e^{(0)}\bigr)_{c,m}^{(\ell,p)}\hat m_{i,\mu} + \bigl(A_{e,1}^{(2)}g_e^{(0)}\bigr)_{c,m}^{(\ell,p)}\hat m_{j,\mu},
\end{aligned}
\label{eq:spin-seed}
\end{equation}
\end{widetext}
while the remaining unseeded sectors start at zero; reversing a directed edge flips the cross-product sign consistently with final Hermitian partner symmetrization.

Across $L_M$ magnetic stages ($k=0,\dots,L_M-1$) reusing the smoothly truncated AO operator graph $\mathcal E_H$ and bond frames, each stage-$k$ transport and edge update is conditioned on the corresponding geometry-layer scalar latent and pairwise spin invariants $[a_e^{(k+1)},\bvec s_e]$ (denoted $a_{ij}^{(k+1)},\bvec s_{ij}$ in Fig.~\ref{fig:architecture}d), where
\begin{equation}
\bvec s_e = \bigl(\hat{\bvec m}_i\cdot\hat{\bvec m}_j,\;\|\hat{\bvec m}_i\|^2,\;\|\hat{\bvec m}_j\|^2,\;\|\hat{\bvec m}_i\times\hat{\bvec m}_j\|^2\bigr)
\label{eq:spin-scalars}
\end{equation}
provides four dimensionless spin invariants (three algebraically independent, since $\|\hat{\bvec m}_i\times\hat{\bvec m}_j\|^2=\|\hat{\bvec m}_i\|^2\|\hat{\bvec m}_j\|^2-(\hat{\bvec m}_i\cdot\hat{\bvec m}_j)^2$). With residual prefactor $\beta=(2L_M)^{-1/2}$, AO-graph neighbour normalization $\gamma_M$, smooth transport envelope $w_e^M$ and stage-wise $(0,+1)$ geometry injections forming $\bar n_i^{(k)}$ and $\bar f_e^{(k)}$, each stage first aggregates bond-frame $\mathrm{SO}(2)$ magnetic messages $\mathcal T_e^{(k)}$ across neighbours:
\begin{multline}
z_i^{(k)} = \bar n_i^{(k)} + \beta\gamma_M\sum_{e\in\mathcal E_H(i)} w_e^M\,\mathcal G_{\mathrm{pair}}\!\bigl(\mathcal T_e^{(k)}\bigl[\mathcal N_T(\bar n_i^{(k)}),\\
\mathcal N_T(\bar n_j^{(k)});\,a_e^{(k+1)},\bvec s_e\bigr]\bigr).
\label{eq:spin-transport}
\end{multline}
Aggregated node states then pass through a gated on-site bilinear self-product $\mathcal P^{(k)}$ that mixes spatial and spin sectors,
\begin{equation}
n_i^{(k+1)} = z_i^{(k)} + \beta\,\mathcal G_{\mathrm{node}}\!\Bigl(\mathcal P^{(k)}\bigl(\mathcal N_P(z_i^{(k)})\bigr)\Bigr),
\label{eq:spin-node-update}
\end{equation}
where $\mathcal P^{(k)}$ evaluates a low-rank ($r_p$) factorized spatial--spin Clebsch--Gordan self-product,
\begin{widetext}
\begin{equation}
\begin{aligned}
\bigl[\mathcal P^{(k)}(x)\bigr]^\lambda_{c,m,\mu}
&= \sum_{\pi:\,\lambda_1,\lambda_2\to\lambda}\sum_{d=1}^{r_p} W^{(k),\pi}_{cd}\\
&\quad\times \sum_{m_1,m_2,\mu_1,\mu_2} C_{\ell_1m_1,\ell_2m_2}^{\ell m}\,K_{s_1\mu_1,s_2\mu_2}^{s\mu}\,
\widehat x^{\lambda_1}_{d,m_1,\mu_1}\,\widehat x^{\lambda_2}_{d,m_2,\mu_2},
\end{aligned}
\label{eq:bilin}
\end{equation}
\end{widetext}
linearly projecting each input sector $\lambda_a$ to $r_p$ channels ($\widehat x^{\lambda_a}_{d,m,\mu}=\sum_{c'}A^{(k),\lambda_a}_{dc'}x^{\lambda_a}_{c',m,\mu}$) before diagonal channel-wise coupling (with fan-in scaling absorbed into the path weights) preserving $|\ell_1-\ell_2|\le\ell\le\ell_1+\ell_2$, $p=p_1p_2$, $|s_1-s_2|\le s\le s_1+s_2$ and $\tau=\tau_1\tau_2$. Updated endpoint nodes and carried edge tensors then drive a gated bond-frame $\mathrm{SO}(2)$ edge update $\mathcal B_e^{(k)}$:
\begin{multline}
f_e^{(k+1)} = \bar f_e^{(k)} + \beta\,\mathcal G_{\mathrm{edge}}\!\Bigl(\mathcal B_e^{(k)}\bigl[\mathcal N_B(n_i^{(k+1)}),\,\mathcal N_B(n_j^{(k+1)}),\\
\mathcal N_E(\bar f_e^{(k)});\,a_e^{(k+1)},\bvec s_e\bigr]\Bigr).
\label{eq:spin-edge-update}
\end{multline}

At all four normalization sites ($\mathcal N_T,\mathcal N_P,\mathcal N_B,\mathcal N_E$) in equations~\eqref{eq:spin-transport}, \eqref{eq:spin-node-update} and~\eqref{eq:spin-edge-update}, the nonmagnetic time-even spin-scalar sector $(0,+1)$ retains standard equivariant separable normalization, whereas all three magnetic and symmetry-breaking sectors $(s,\tau)\in\{(0,-1),(1,+1),(1,-1)\}$ pass through entity-local, sector-wise SoftRMSNorm. For a graph entity $\nu$ (node $i$ or directed edge $e$) and magnetic sector $\lambda=(\ell,p,s,\tau)$ with components $x_{\nu,c,m,\mu}^\lambda$ ($c\in\{1,\dots,C_\lambda\}$, $m\in\{-\ell,\dots,\ell\}$ and $2s+1$ spin components $\mu$) and total real dimension $D_\lambda=C_\lambda(2\ell+1)(2s+1)$, SoftRMSNorm computes the invariant sector root-mean-square amplitude $r_{\nu,\lambda}$ and applies
\begin{widetext}
\begin{equation}
\begin{aligned}
r_{\nu,\lambda} &= \sqrt{\frac{1}{D_\lambda}\sum_{c=1}^{C_\lambda}\sum_{m=-\ell}^{\ell}\sum_{\mu}\bigl(x_{\nu,c,m,\mu}^\lambda\bigr)^2},\\
\bigl[\operatorname{SoftRMSNorm}(x)\bigr]_{\nu,c,m,\mu}^\lambda
&= \frac{\gamma_c^\lambda}{\sqrt{1 + \bigl(r_{\nu,\lambda}/\sigma_\lambda\bigr)^2}}\,x_{\nu,c,m,\mu}^\lambda
= \frac{\gamma_c^\lambda\,\sigma_\lambda}{\sqrt{\sigma_\lambda^2 + r_{\nu,\lambda}^2}}\,x_{\nu,c,m,\mu}^\lambda ,
\end{aligned}
\label{eq:soft-rms}
\end{equation}
\end{widetext}
where $\sigma_\lambda=\exp(\rho_\lambda)>0$ is a learnable per-sector crossover scale and $\gamma_c^\lambda\in\mathbb R$ are learnable channel-wise gains shared across $(m,\mu)$. Unlike standard finite-$\epsilon$ RMSNorm ($\gamma x/\sqrt{r^2+\epsilon}$), which amplifies small magnetic features near collinearity by up to $\epsilon^{-1/2}$, SoftRMSNorm acts in the weak-signal limit ($r_{\nu,\lambda}\ll\sigma_\lambda$) such that the radial normalization factor approaches unity as $r_{\nu,\lambda}\to 0$, leaving the learned channel gain $\gamma_c^\lambda$ as the smooth linear response coefficient with vanishing scale derivative, while saturating smoothly to bounded RMS normalization ($\gamma_c^\lambda\sigma_\lambda\,x_{\nu,c,m,\mu}^\lambda/r_{\nu,\lambda}$) at large amplitudes ($r_{\nu,\lambda}\gg\sigma_\lambda$). Because $r_{\nu,\lambda}$ is an $\mathrm E(3)_{\mathrm{space}}\times\mathrm{SO}(3)_{\mathrm{spin}}\times\{I,\mathcal T\}$ scalar invariant and no mean subtraction is performed, SoftRMSNorm preserves exact equivariance across all spatial-parity and moment-reversal sectors. Analytical gain profiles, near-collinear perturbation scaling (reducing the maximum Hamiltonian change at $0.01^\circ$ canting by a factor of $1{,}967$ on a three-site probe) and a paired pre-refinement MnTe ablation lowering the zero-shot $128$-atom domain-wall band RMSE from $17.93$ to $2.28\,\mathrm{meV}$ across the magnetic message-passing stages are detailed in Supplementary Section~S2.3, Supplementary Fig.~S1 and Supplementary Table~S3.

Finally, the dual readout (Fig.~\ref{fig:architecture}g) decodes terminal ($k=L_M$) node and edge representations conditioned on $a_e^{\mathrm{fin}}$ into all four Pauli channels with real orbital matrices $(A_{0,e},B_{0,e},\bvec A_e,\bvec B_e)$ via inverse Wigner--Eckart Clebsch--Gordan blocks:
\begin{widetext}
\begin{equation}
\begin{aligned}
H_{\theta,e}^{\mathrm{NR}} &= \sum_{(s,\tau)}\mathcal D_{e,(s,\tau)}^{\mathrm{NR}}\!\bigl[n_{i,j}^{(L_M),(s,\tau)},\,f_e^{(L_M),(s,\tau)};\,a_e^{\mathrm{fin}}\bigr]\cdot\Sigma_{(s,\tau)},\\
\Delta H_{\theta,e}^{\mathrm{SOC}} &= \sum_{(s,\tau)}\mathcal D_{e,(s,\tau)}^{\mathrm{SOC}}\!\Bigl[\mathcal R_{\mathrm{CG}}\bigl(n_{i,j}^{(L_M)},f_e^{(L_M)}\bigr)_{(s,\tau)};\,a_e^{\mathrm{fin}}\Bigr]\cdot\Sigma_{(s,\tau)},\\
\widetilde H_{\theta,e} &= H_{\theta,e}^{\mathrm{NR}} + \eta_{\mathrm{SOC}}\,\Delta H_{\theta,e}^{\mathrm{SOC}},
\end{aligned}
\label{eq:readout}
\end{equation}
\end{widetext}
where $\Sigma_{(0,+1)}=I_2$, $\Sigma_{(0,-1)}=\mathrm i I_2$, $\Sigma_{(1,-1)}=\bvec\sigma$ and $\Sigma_{(1,+1)}=\mathrm i\bvec\sigma$. In the nonrelativistic branch, $\mathcal D_{e,(s,\tau)}^{\mathrm{NR}}$ maps each factorized spin sector directly onto its corresponding Pauli channel, preserving exact $\mathrm E(3)_{\mathrm{space}}\times\mathrm{SO}(3)_{\mathrm{spin}}\times\{I,\mathcal T\}$ equivariance. When the system-level relativistic switch $\eta_{\mathrm{SOC}}\in\{0,1\}$ is enabled ($\eta_{\mathrm{SOC}}=1$ for CrI$_3$ and CrSBr; $\eta_{\mathrm{SOC}}=0$ for nonrelativistic MnTe), $\mathcal R_{\mathrm{CG}}$ recouples spatial $\ell$ and spin $s$ indices $(\ell\otimes s\to J)$ before decoding $\mathrm E(3)_{\mathrm{joint}}\times\{I,\mathcal T\}$ relativistic corrections across all four Pauli sectors, followed by reciprocal-edge Hermitian symmetrization. The loss supervises the total Hamiltonian, so contributions common to both symmetry classes need not have a unique assignment to the two branches. Explicit gate definitions, Clebsch--Gordan spin couplings, layer widths, cutoffs and reference moments are listed in Supplementary Section~S2 and Supplementary Table~S2.

\subsection{Reference cDFT datasets, model training and evaluation}\label{sec:dft}

Reference spinor Hamiltonian and overlap matrices are computed using noncollinear cDFT in OpenMX~\cite{Ozaki2003} with the Perdew--Burke--Ernzerhof (PBE) exchange--correlation functional~\cite{Perdew1996}, norm-conserving pseudopotentials and no Hubbard $U$ correction, employing TZDP localized numerical atomic-orbital basis sets for monolayer CrI$_3$ (Cr6.0-s3p2d1, I7.0-s3p2d2) and bulk MnTe (Mn6.0-s3p2d1, Te7.0-s3p2d2) and a DZP/TZ-s basis for bilayer CrSBr (Cr6.0-s3p2d1, S7.0-s2p2d1, Br7.0-s3p2d1), with prescribed input reference moments $m_{\mathrm{ref}}=3.0\,\mu_{\mathrm B}$ on Cr (CrI$_3$, CrSBr) and $5.0\,\mu_{\mathrm B}$ on Mn (MnTe). Spin--orbit coupling is included for CrI$_3$ and CrSBr and omitted for nonrelativistic MnTe. Self-consistent field (SCF) calculations employ RMM-DIISH mixing and quadratic magnetic penalty constraints~\cite{Kurz2004cDFT,Ma2015cDFT}, converging transition-metal moment directions to within $0.25^\circ$ of their target orientations (Supplementary Section~S3 and Supplementary Table~S4). The reference Hamiltonians retain the auxiliary magnetic constraint potential used to obtain the prescribed moment directions; we separately assess its spectral contribution in six MnTe configurations by subtracting the converged constraint potential at fixed electronic density (Supplementary Section~S4.2 and Supplementary Table~S13).

To decouple pure magnetic response from lattice distortions in small supercells ($32$ atoms for CrI$_3$ and MnTe; $48$ atoms for bilayer CrSBr), each dataset includes $1{,}000$ planned configurations ($1{,}275$ unique geometries across the three materials) spanning two complementary regimes. Specifically, $200$ configurations pair $25$ equilibrium, strained or stacked frames with eight distinct magnetic texture families, while $800$ configurations pair $400$ thermally deformed frames---sampled by canonical NVT molecular dynamics using a pretrained DPA-3.1 interatomic potential~\cite{Zhang2025DPA3}---with two contrasting spin configurations separated by $\ge 45^\circ$. In CrSBr, stacking registries and interlayer spacing offsets are sampled independently under tethered bilayer dynamics to span the stacking and interlayer-spacing range of twisted moir\'e geometries without delamination. Uniform global $\mathrm{SO}(3)$ spin rotations are applied to SOC-enabled CrI$_3$ and CrSBr samples and omitted as exact symmetries in nonrelativistic MnTe. Trajectory-grouped splits with farthest-point subsampling prevent cross-split leakage, yielding $2{,}998$ verified SZP operators ($999$ CrI$_3$, $1{,}000$ CrSBr and $999$ MnTe) partitioned into $779$, $720$ and $727$ training configurations (plus $86/120/112$ validation and $134/160/160$ held-out test configurations; $134/160/159$ raw cDFT test benchmarks; Supplementary Tables~S5 and~S6).

Models are supervised directly on compact real-space operator matrices without eigensolves. For each configuration with $N_{\mathrm{ent}}$ complex spinor matrix entries across all directed edges $e\in\mathcal E_H$ (weighting reciprocal Hermitian partners symmetrically), the per-configuration Frobenius loss (in $\mathrm{eV}^2$) is
\begin{equation}
\mathcal L = \frac{1}{N_{\mathrm{ent}}}\sum_{e\in\mathcal E_H} \bigl\|\widetilde H_{\theta,e} - \tilde H_{e}\bigr\|_F^2 ,
\label{eq:sample-loss}
\end{equation}
averaged over paired-geometry minibatches sharing identical atomic coordinates $\bvec R$ with contrasting spin textures. Forward and backward passes execute in single precision (FP32) across four GPUs, while the Muon optimizer~\cite{Jordan2024Muon} maintains double-precision (FP64) master weights and momentum with FP32 Newton--Schulz orthogonalization under a cosine learning-rate schedule (Supplementary Tables~S2 and~S16).

All accuracy benchmarks are evaluated in double precision (FP64) using analytical SZP overlap matrices directly against raw full-basis OpenMX cDFT references (Extended Data Table~\ref{edtab:heldout}, Figs.~\ref{fig:cri3-val1024}, \ref{fig:crsbr-moire}b and~\ref{fig:mnte}a--e, Extended Data Fig.~\ref{edfig:crsbr-val924}a--c, Supplementary Section~S4 and Supplementary Tables~S7--S13). Each small-cell spectrum is referenced to its fixed-electron chemical potential and compared against Mulliken atomic moments, whereas large-cell extrapolation benchmarks retain the cDFT reference energy without fitting a rigid shift.

\subsection{Non-orthogonal KPM and sparse shift-invert spectral solvers}\label{sec:kpm}

Because exact diagonalization becomes prohibitive beyond a few thousand atoms, mesoscopic electronic spectra are evaluated in double precision directly from the predicted spinor Hamiltonian $\widetilde H_\theta$ and analytical spatial overlap $\tilde S$ via the non-orthogonal kernel polynomial method (KPM)~\cite{Weisse2006}. In the symmetrically orthogonalized L\"owdin orbital gauge, $H_{\mathrm L}=(\tilde S\otimes I_2)^{-1/2}\widetilde H_\theta(\tilde S\otimes I_2)^{-1/2}$, matrix-free applications of $H_{\mathrm L}$ avoid dense or sparse matrix factorizations entirely by evaluating $\tilde S^{-1/2}$ through a shifted Chebyshev polynomial expansion on $[\lambda_{\min}(\tilde S),\lambda_{\max}(\tilde S)]$, whose application cost scales as $O(N_{\mathrm{nz}}\sqrt{\kappa(\tilde S)})$. Affine rescaling with padded enclosing spectral bounds $[E_{\min},E_{\max}]$ maps the spectrum of $H_{\mathrm L}$ strictly into $(-1,1)$:
\begin{equation}
\begin{aligned}
\bar H_{\mathrm L} &= \frac{H_{\mathrm L} - bI}{a},\\
a &= \frac{E_{\max}-E_{\min}}{2},
\qquad
b = \frac{E_{\max}+E_{\min}}{2}.
\end{aligned}
\label{eq:kpm-rescale}
\end{equation}

Chebyshev moments $\mu_n^{(\alpha)} = \operatorname{Tr}\bigl[(I_{\mathrm{orb}}\otimes\sigma_\alpha)\,T_n(\bar H_{\mathrm L})\bigr]$ (with $\sigma_0=I_2$) are evaluated via stochastic trace estimation (or exact primitive-orbital tracing for unfolded spectra), exploiting $[\sigma_\alpha, \tilde S\otimes I_2]=0$ so that spin-resolved Pauli spectra require no additional metric transformation. Undamped moments determine the chemical potential by electron-number conservation. Jackson-damped moments reconstruct total and orbital-projected densities of states (PDOS) as well as primitive-cell-unfolded spectral functions $A(\mathbf k,E)$~\cite{Popescu2012Unfold}. For real-space imaging, we separately expand a normalized Gaussian energy filter centred at the selected energy without Jackson damping; the resulting site-resolved charge and signed Pauli spectral weights have units of states per eV per atom. Throughout, we denote energy-resolved spin spectra by $S_\alpha(E)$, Gaussian-filtered local spin spectral weights by $s_\alpha(\bvec r)$ and occupied-state Mulliken magnetic moments by $\bvec m_i$. All KPM evaluations execute fully GPU-resident---either from archived operators or directly from single- or multi-GPU row-sharded inference with on-GPU analytical $\tilde S$ assembly, NVLink peer halo exchange and zero operator disk I/O. Complementarily, $\Gamma$-point frontier eigenstates in moderate twisted supercells and bulk nodal controls are computed via in-core double-precision shift-invert Lanczos diagonalization (moment counts, probe numbers, tolerances and window parameters in Supplementary Section~S5 and Supplementary Tables~S15 and~S18).

\subsection{Spectral conditioning, GPU scaling and computational cost}\label{sec:scaling}

Contracting full-basis multi-zeta cDFT operators into the compact SZP valence basis eliminates high-lying split-valence and polarization shells, shrinking orbital counts by $1.52$--$1.97\times$, Hamiltonian non-zeros ($N_{\mathrm{nz}}$) by $2.30$--$3.95\times$, generalized spectral widths $W=E_{\max}-E_{\min}$ by $12.3$--$17.7\times$ ($258$--$445$ down to $21$--$25\,\mathrm{eV}$) and overlap condition numbers $\kappa(S)$ by $10.0$--$65.2\times$ (Extended Data Fig.~\ref{edfig:scaling}a and Supplementary Table~S14). Because outer Chebyshev order scales linearly with $W$ at fixed energy resolution while each operator action applies $S^{-1/2}$ twice at inner degree $\propto\sqrt{\kappa(S)}$~\cite{Weisse2006}, an asymptotic KPM work-reduction proxy relative to full multi-zeta references is
\begin{equation}
\frac{\widehat C_{\mathrm{ref}}}{\widehat C_{\mathrm{SZP}}}
= \frac{N_{\mathrm{nz,ref}}}{N_{\mathrm{nz,SZP}}}\,\frac{W_{\mathrm{ref}}}{W_{\mathrm{SZP}}}\sqrt{\frac{\kappa_{\mathrm{ref}}}{\kappa_{\mathrm{SZP}}}},
\label{eq:kpm-proxy}
\end{equation}
giving estimated work reductions of $529.9\times$ for CrI$_3$, $212.1\times$ for CrSBr (matched SOC-off pair) and $136.4\times$ for MnTe. We timed the 1,024-atom CrI$_3$ spiral on a single A100 in FP64. Matching the Jackson broadening near $E_{\mathrm F}$ ($\sim98\,\mathrm{meV}$) required 5,572 moments for TZDP and 570 for SZP. The recurrence speedups were $459\times$ with the matrix-free polynomial solver (8 probes) and $26.4\times$ (8 probes) to $30.7\times$ (64 probes) with direct sparse Cholesky factorization (cuDSS; Fig.~\ref{fig:benchmarks}e). A separate comparison matched the broadening at the centre of each spectrum ($\sim109\,\mathrm{meV}$), using 512 SZP moments and yielding a $513.7\times$ recurrence speedup (Supplementary Table~S14).

This spectral conditioning enables linear double-precision scaling on $80\,\mathrm{GiB}$ A100 GPUs (Extended Data Fig.~\ref{edfig:scaling}b,c and Supplementary Table~S15). On a single GPU, $1{,}024$--$10{,}000$-atom MnTe KPM DOS, energy-window imaging and unfolding complete in $5.1$--$202.9\,\mathrm{s}$ alongside $2.1\,\mathrm{s}$ for $924$-atom CrSBr shift-invert diagonalization, while partitioned operator inference scales to $1{,}000{,}000$ atoms ($6.0\times 10^7$ blocks in $20.0\,\mathrm{min}$) within $7.9$--$17.2\,\mathrm{GiB}$ of GPU memory. Retaining compact operators in device memory eliminates operator disk I/O entirely ($\le 3.1\times 10^{-14}$ DOS parity versus archived KPM): on one A100, $99{,}856$-atom direct inference ($114.3\,\mathrm{s}$), on-GPU analytical $\tilde S$ assembly ($0.22\,\mathrm{s}$), $128$-moment/$4$-probe DOS ($71.9\,\mathrm{s}$) and $1{,}336$th-order imaging ($24.8\,\mathrm{min}$) fit within $22.7\,\mathrm{GiB}$ resident ($30.1\,\mathrm{GiB}$ peak). Row-sharding the same zero-disk pipeline across four NVLink-connected A100 GPUs (with zero host-staged halo) reaches $1{,}000{,}000$ atoms ($1.8\times 10^7$ spinor orbitals) at $56.9\,\mathrm{GiB}$ resident per GPU ($61.0\,\mathrm{GiB}$ peak, $22.2\,\mathrm{GiB}$ host memory), delivering the DOS $9.3\,\mathrm{min}$ after launch ($187.7\,\mathrm{s}$ kernel; $r=0.999998$ versus $99{,}856$ atoms) and full-cell $1{,}336$th-order imaging in $64.8\,\mathrm{min}$. On the same four-GPU pipeline, each texture of the noncollinear $1{,}006{,}560$-atom ($18.12\times 10^6$ spinor orbitals) MnTe meron and paired uniform control runs within $57.3\,\mathrm{GiB}$ sampled peak GPU memory per card ($22.3\,\mathrm{GiB}$ host memory), taking $270.7\,\mathrm{s}$ for neural inference, $742.5\,\mathrm{s}$ for $512$-moment DOS plus $88$-group radial and sublattice PDOS, and $3{,}827.3\,\mathrm{s}$ for $1{,}334$th-order $+0.18\,\mathrm{eV}$ full-cell window imaging ($82.4\,\mathrm{min}$ end-to-end).

Across the post-cDFT workflow (Extended Data Fig.~\ref{edfig:scaling}d and Supplementary Table~S16), four-GPU training of all three production models requires $17.3\,\mathrm{GPU\text{-}h}$ combined ($3.8$--$8.3\,\mathrm{GPU\text{-}h}$ per material). Compact SZP label refinement across $2{,}000$ logged primary-wave small-cell configurations consumes $607\,\mathrm{CPU\text{-}h}$ ($0.30\,\mathrm{CPU\text{-}h}$ per cell, excluding raw small-cell cDFT generation). The remaining $1{,}000$ configurations ran on a secondary cluster reporting $32.1$ task-hours without per-core CPU accounting.

\subsection{Mesoscopic application protocols}\label{sec:apps-methods}

\noindent\emph{Monolayer \texorpdfstring{CrI$_3$}{CrI3} thermal ensembles.}
We fitted a fixed-length Heisenberg model with three exchange shells and single-ion easy-axis anisotropy to 40 spin--orbit-coupled cDFT energies of 32-atom CrI$_3$ cells after subtracting the constraint penalty. We sampled spin directions by Monte Carlo (MC) and lattice displacements independently by DPA-3.1 molecular dynamics in the canonical ensemble. For each temperature with both types of disorder, we paired the snapshots one to one and evaluated the same configurations with either perturbation alone. The electronic spectra are conditional on these prescribed configurations. Electronic moments obtained from the predicted Hamiltonians were not fed back into the MC sampling. We evaluated Cr spin spectra along the laboratory $z$ axis and the instantaneous local spin directions and unfolded spectra at $\Gamma$, M and K (Extended Data Fig.~\ref{edfig:cri3-thermal-spectra}, Supplementary Section~S6.1 and Supplementary Table~S17).

\noindent\emph{Twisted bilayer CrSBr.}
Commensurate bilayer supercells satisfying minimal lattice-matching strain are generated and relaxed with DPA-3.1 to $<0.01\,\mathrm{eV}\,\text{\AA}^{-1}$ residual force at $9.25^\circ$ ($924$ atoms, cDFT benchmark) and across four small-angle moir\'e cells from $3.000^\circ$ ($4{,}374$ atoms) down to $1.089^\circ$ ($33{,}234$ atoms). The relaxed moir\'e structures exhibit smooth AB-to-AA Cr-midplane corrugation spanning $8.57$--$9.67$\,\AA; the $306$ training geometries span $7.735$--$9.637$\,\AA, leaving a small extrapolation of approximately $0.03$\,\AA\ near the AA maximum. On identical relaxed coordinates, easy-axis AFM and FM configurations are evaluated via GPU-resident double-precision KPM for $[-1,1]\,\mathrm{eV}$ layer-resolved spin PDOS and $+0.155\,\mathrm{eV}$ ($\sigma=0.05\,\mathrm{eV}$) real-space imaging across all four angles, supplemented by in-core double-precision $\Gamma$-point shift-invert diagonalization ($32$ states spanning the stoichiometric valence and conduction edges) at $3.000^\circ$, $2.027^\circ$ and $1.516^\circ$. At $2.027^\circ$ ($9{,}582$ atoms), three smooth in-plane noncollinear upper-layer spin textures (AA-FM/AB-AFM, AB-FM/AA-AFM and uniform $90^\circ$-canted) together with four equal-area shifted-core and flattened-$d_z$ controls are evaluated under the identical KPM and $32$-state shift-invert protocol, and the three noncollinear textures are additionally evaluated via GPU-resident FP64 KPM on the full $1.089^\circ$ ($33{,}234$-atom) relaxed lattice (Supplementary Section~S6.2 and Supplementary Tables~S18 and~S19).

\noindent\emph{Bulk MnTe walls, nodal control and two-dimensional V--AV textures.}
MnTe wall cells contain two opposite-winding walls and have uniform controls on the same lattice. The 256-atom cDFT benchmarks use a periodic profile with a $10$--$90\%$ wall-normal width $w_\perp=4\,\mathrm{nm}$ for both $180^\circ$ and $60^\circ$ rotations (Supplementary Section~S6.3). The KPM scan uses hyperbolic-tangent walls with widths measured along $\mathbf a_1$. Direct validation also includes six $32$-atom cells (two collinear/coplanar controls and four strongly noncoplanar chiral cells with $\chi_{\max}=0.863$--$0.959$, evaluated with explicit $V_{\mathrm{pen}}$ subtraction; Supplementary Table~S13); bulk nodal invariance compares shift-invert eigenstates across $[100]$, $[010]$, $[001]$ and $[111]$ orientations along $(0.2,0.12,k_z)$, and width scans span $w=2$--$120\,\mathrm{nm}$ ($116$--$6{,}828$ atoms) using matched double-precision KPM. Two-dimensional topological textures tile a $50.6\times 51.0\,\mathrm{nm}$ orthorhombic supercell ($67{,}200$ atoms) with doubly-periodic Jacobi-theta V--AV azimuths (planar vortices), smooth $r_{\mathrm c}=2.5\,\mathrm{nm}$ out-of-plane cores (merons) and a gradient-matched zero-winding $\mathrm{sech}^2$ polar-tilt control (in the $xz$ plane with $\theta(\bvec r)=\theta_0\sum_j\mathrm{sech}^2(r_j/r_{\mathrm c})$ and $\theta_0=2.24225\,\mathrm{rad}$). These textures are evaluated under paired two-seed ($16$-probe) GPU-resident KPM across $104$ radial and sublattice groups and four-point momentum unfolding, alongside $10{,}752$-atom $x/y/45^\circ$ anisotropic-wall tensor controls (Supplementary Section~S6.3 and Supplementary Table~S18).

For the million-atom calculation, the same Jacobi-theta meron construction tiles a $466\times 270$ orthorhombic cell ($196.63\times 196.72\times 0.68\,\mathrm{nm}$, $1{,}006{,}560$ atoms, $98.3\,\mathrm{nm}$ V--AV spacing, $r_{\mathrm c}=5.0\,\mathrm{nm}$), yielding discrete Berg--L\"uscher core charges~\cite{Berg1981TopoCharge} $Q_{\mathrm{BL}}=\pm 0.4993$ (summing to $1.3\times 10^{-17}$) and a maximum nearest-neighbour canting angle of $11.8^\circ$. This texture is paired with an identical-order uniform $[100]$ control at the $\Gamma$-point ($k_z=0$ slice) using four-probe paired common-random-number (CRN) double-precision KPM, evaluating $512$-moment DOS across $88$ radial and sublattice groups spanning $0$--$46\,\mathrm{nm}$ together with $1{,}334$th-order $+0.18\,\mathrm{eV}$ ($\sigma=0.05\,\mathrm{eV}$) full-cell Gaussian window imaging.

\subsection*{Data availability}
The training datasets, compact valence-basis labels, trained model checkpoints and processed data supporting the findings of this study will be made publicly available upon publication, and are available from the corresponding author upon reasonable request.

\subsection*{Code availability}
The DeePTB-Spin source code and scripts used to generate the results of this study will be made publicly available upon publication.

\subsection*{Acknowledgements}
We thank Ruichen Li and Shenzhen Xu for helpful discussions and valuable support during the early stage of this work. We acknowledge support from the Advanced Materials--National Science and Technology Major Project (No.\ 2025ZD0618401), the National Natural Science Foundation of China (No.\ 12504285), and the Basic Research Program of Jiangsu (No.\ BK20250472). Computations were performed at the Supercomputing Center of the University of Science and Technology of China (USTC).

\subsection*{Author contributions} Q.G. conceived and supervised the project, provided guidance throughout the study and revised the manuscript. T.X. developed the theoretical framework, implemented the software, performed the calculations, analysed the data and drafted the manuscript. J.Z. contributed to scientific discussions and manuscript review. All authors discussed the results and approved the final version of the manuscript.

\subsection*{Competing interests} The authors declare no competing interests.

\bibliography{references}

\clearpage
\onecolumngrid
\section*{Extended Data}

\setcounter{figure}{0}
\renewcommand{\figurename}{Extended Data Fig.}
\renewcommand{\thefigure}{\arabic{figure}}
\setcounter{table}{0}
\renewcommand{\tablename}{Extended Data Table}
\renewcommand{\thetable}{\arabic{table}}
\makeatletter
\@ifundefined{theHfigure}{}{\renewcommand{\theHfigure}{ED.\arabic{figure}}}
\@ifundefined{theHtable}{}{\renewcommand{\theHtable}{ED.\arabic{table}}}
\makeatother

\begin{table*}[ht]
\centering
\caption{\textbf{Held-out small-cell accuracy across the $453$ configurations with full-basis cDFT benchmarks.} Double-precision evaluation across $32$-atom monolayer CrI$_3$ ($134$ samples, TZDP), $48$-atom bilayer CrSBr ($160$ samples, DZP/TZ-s) and $32$-atom bulk MnTe ($159$ samples, TZDP). Each entry reports MAE / RMSE; $A_0$ and $\bvec A$ (equation~\eqref{eq:split}) compare predicted operators against compact SZP targets (full four-sector errors in Supplementary Table~S7), whereas $[-2,2]\,\mathrm{eV}$ band energies, indirect band gaps and occupied-state Mulliken atomic vector moment errors ($\|\bvec m_i^\theta-\bvec m_i^{\mathrm{cDFT}}\|$, in $\mathrm{m}\mu_{\mathrm B}=10^{-3}\,\mu_{\mathrm B}$) are evaluated directly against full-basis cDFT using fixed-electron chemical potentials (compact-label $[-2,2]\,\mathrm{eV}$ band MAEs/RMSEs relative to full-basis cDFT are $0.247/0.330$, $0.232/0.335$ and $0.321/0.426\,\mathrm{meV}$; Supplementary Tables~S7 and~S8).}
\label{edtab:heldout}
\footnotesize
\setlength{\tabcolsep}{4pt}
\begin{tabular*}{\linewidth}{@{\extracolsep{\fill}}lrccccc}
\toprule
Material & Samples & $A_0$ & $\bvec A$ & Bands & Indirect gap & Moments \\
 & & (meV) & (meV) & (meV) & (meV) & ($\mathrm{m}\mu_{\mathrm B}$) \\
\midrule
CrI$_3$ & $134$ & $0.278 / 0.593$ & $0.063 / 0.117$ & $1.417 / 2.160$ & $1.477 / 1.979$ & $0.812 / 1.121$ \\
CrSBr & $160$ & $0.341 / 0.658$ & $0.117 / 0.207$ & $2.360 / 3.939$ & $3.963 / 6.009$ & $1.136 / 1.825$ \\
MnTe & $159$ & $0.791 / 1.429$ & $0.299 / 0.522$ & $2.677 / 3.636$ & $4.576 / 5.877$ & $2.537 / 3.930$ \\
\bottomrule
\end{tabular*}
\end{table*}

\begin{figure*}[tp]
\centering
\includegraphics[width=0.96\linewidth]{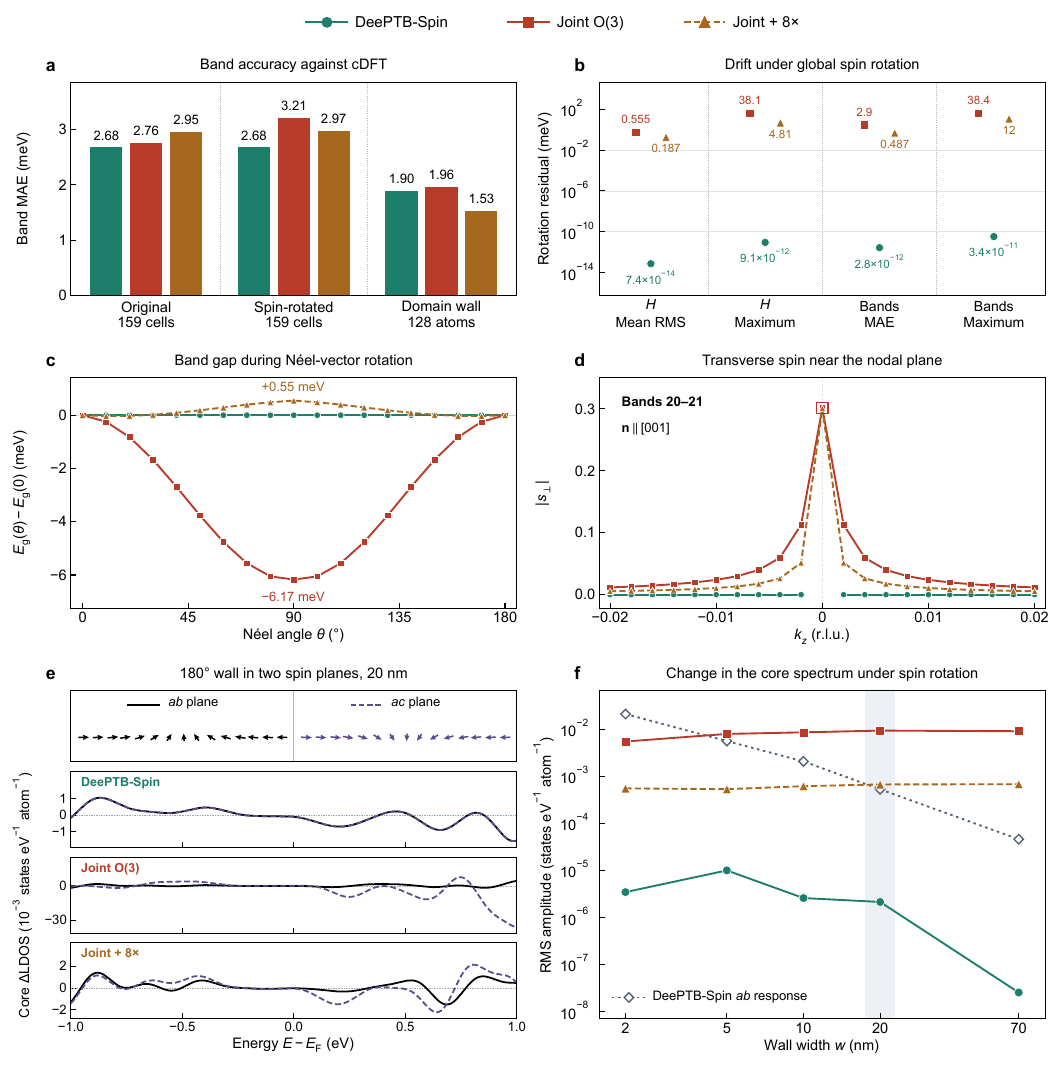}
\caption{\textbf{Independent spin rotations in MnTe without SOC.}
DeePTB-Spin and the two joint-rotation models of Fig.~\ref{fig:benchmarks}b,c were trained for 40,000 updates each.
\textbf{a}, Band MAE against cDFT for 159 held-out configurations, their globally spin-rotated counterparts and a 128-atom wall in its original orientation. For DeePTB-Spin without SOC, global spin rotations induce exact unitary spinor similarity transformations commuting with $\tilde S\otimes I_2$, so the rotated-set MAE of $2.68\,\mathrm{meV}$ follows from the original set by symmetry. Panel \textbf{b} tests this invariance independently on 60 pairs.
\textbf{b}, Residuals for 60 pairs related by spin rotation. Hamiltonian metrics give the mean pairwise RMS and maximum elementwise residual after transforming the spin basis. Band metrics pool all sampled eigenvalues at five wave vectors within $\pm2\,\mathrm{eV}$ (Supplementary Table~S12; Supplementary Table~S10 instead weights each rotation pair equally).
\textbf{c}, Bulk gap relative to its value for the N\'eel vector along $[001]$. Labels give the signed change at $[100]$.
\textbf{d}, Transverse spin magnitude of bands 20 and 21 along the path in Fig.~\ref{fig:benchmarks}c for $[001]$. At $k_z=0$ the DeePTB-Spin doublet is degenerate, so the basis-dependent single-state value is omitted.
\textbf{e}, Core LDOS relative to uniform MnTe for a 20-nm-wide $180^\circ$ wall in a 1,140-atom cell. Arrows show one Mn sublattice in two spin planes related by a $90^\circ$ spin rotation. Vertical scales differ.
\textbf{f}, RMS difference between the two core responses over 201 energies within $\pm1\,\mathrm{eV}$. Grey diamonds give the RMS of the DeePTB-Spin $ab$ response; relative discrepancies quoted in the main text use each model's own $ab$-plane RMS response as the denominator. Shading marks the width in \textbf{e}. Both panels use 512 KPM moments and eight paired probes with one seed.}
\label{edfig:spin-equivariance}
\end{figure*}

\begin{figure*}[tp]
\centering
\includegraphics[width=\linewidth]{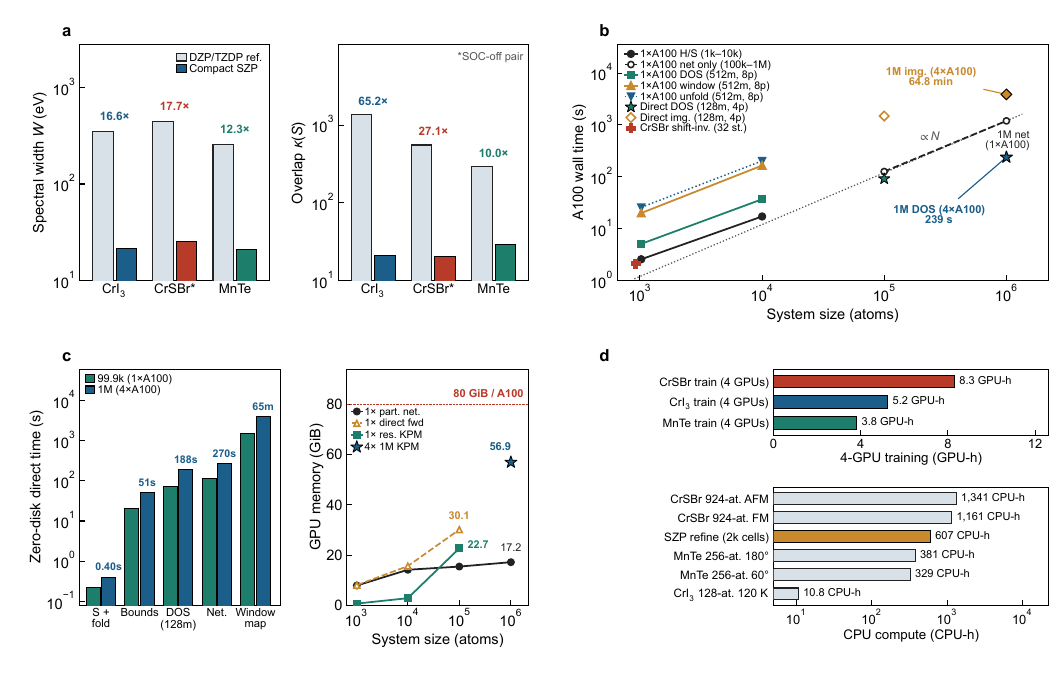}
\caption{\textbf{Spectral conditioning, double-precision A100 scaling to $10^6$ atoms and computational cost.}
\textbf{a}, Estimated KPM work-reduction proxy ($\widehat C_{\mathrm{ref}}/\widehat C_{\mathrm{SZP}}$: $530\times$ for CrI$_3$, $212\times$ for SOC-off CrSBr and $136\times$ for MnTe; measured timings in Supplementary Table~S14) decomposed into generalized spectral width $W$ (left, $\mathrm{eV}$) and overlap condition number $\kappa(S)$ (right) for full DZP/TZDP references versus compact SZP operators.
\textbf{b}, Double-precision A100 wall-time scaling from $924$ to $1{,}000{,}000$ atoms on the same inference and spectral-solver implementation ($60$ blocks per MnTe atom; unconnected across task boundaries): single-A100 partitioned MnTe inference with $\widetilde H_\theta/\tilde S$ export ($1{,}024$--$10{,}000$ atoms) or evaluation only ($99{,}856$--$1{,}000{,}000$ atoms), $512$-moment/$8$-probe KPM DOS, window imaging and unfolding ($1{,}024$--$10{,}000$ atoms), $924$-atom CrSBr shift-invert ($32$ states), and direct KPM ($128$ moments, $4$ probes) at $99{,}856$ atoms ($1\times\mathrm{A100}$) and $1{,}000{,}000$ atoms ($4\times\mathrm{A100}$). Dotted line marks ideal $O(N)$ scaling.
\textbf{c}, Selected stages of memory-resident direct KPM without operator disk I/O or host halo staging ($128$ moments, $4$ probes; left) comparing $99{,}856$ atoms ($1\times\mathrm{A100}$) with $1{,}000{,}000$ atoms ($1.8\times 10^7$ spinor orbitals, row-sharded across $4\times\mathrm{A100}$), alongside per-GPU peak and resident memory (right; complete stage timings in Methods and Supplementary Table~S15).
\textbf{d}, Separate compute cost axes comparing four-GPU model training ($\mathrm{GPU\text{-}h}$, top) with CPU-allocated SZP label refinement ($2{,}000$ small cells, excluding raw small-cell cDFT generation) and single large-cell cDFT benchmarks ($\mathrm{CPU\text{-}h}$, bottom).}
\label{edfig:scaling}
\end{figure*}

\begin{figure*}[tp]
\centering
\includegraphics[width=\linewidth]{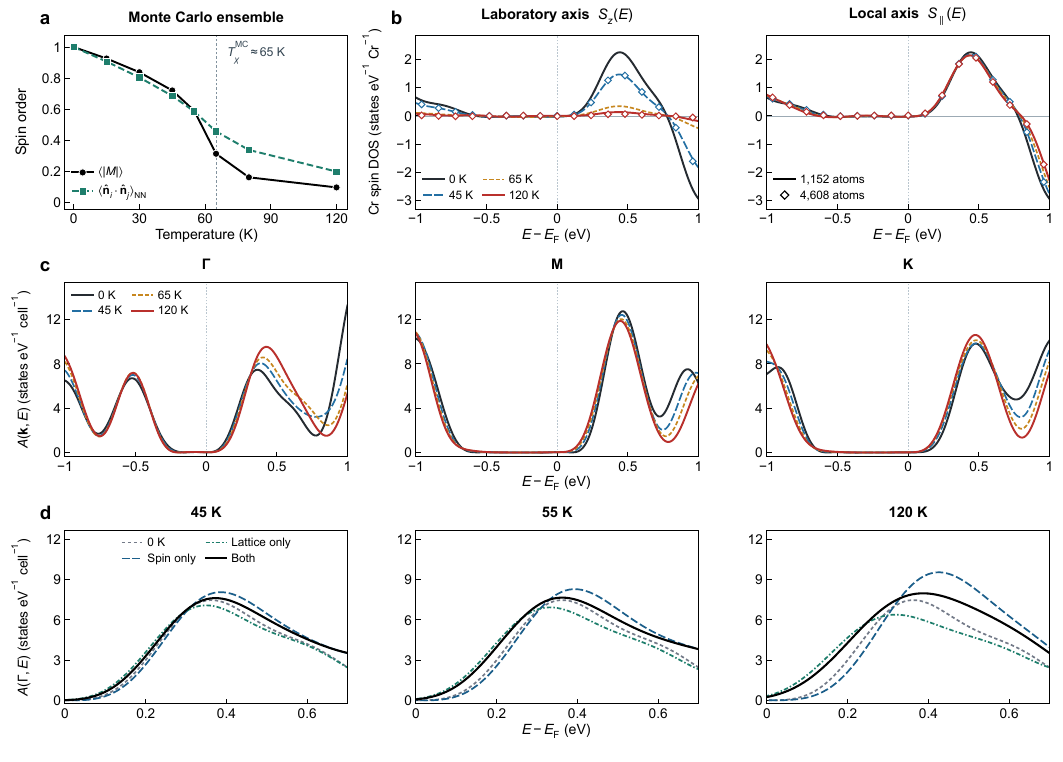}
\caption{\textbf{Electronic spectra of monolayer CrI$_3$ under thermal spin and lattice disorder.}
\textbf{a}, Mean magnetization magnitude per spin $\langle |M|\rangle$ and nearest-neighbour spin correlation for the $1{,}152$-atom supercell. A fixed-length Heisenberg model supplies the spin orientations by Monte Carlo (MC) sampling. The vertical line marks the susceptibility maximum of this finite MC system.
\textbf{b}, Cr spin densities of states projected onto the laboratory $z$ axis (left) and each Cr site's instantaneous spin direction (right). Lines show signed ensemble-mean spectra for the $1{,}152$-atom cell (main-text retention ratios are calculated for each snapshot before averaging). Open diamonds sample the $4{,}608$-atom spectra at 45 and 120 K at every twelfth energy point. The two projections differ strongly at 120 K.
\textbf{c}, Spectral functions unfolded to the primitive cell at $\Gamma$, M and K. Panels \textbf{b} and \textbf{c} use the reference lattice with spin disorder only.
\textbf{d}, Conduction-side spectra at $\Gamma$ for the ordered reference (0 K), spin disorder alone, lattice displacements alone and both perturbations together. Each joint calculation pairs an MC spin configuration with an independently sampled molecular-dynamics configuration at the same temperature. At 120 K, the peak for spin disorder alone lies above the reference peak in energy, whereas the peak for lattice disorder alone lies below it.
Spectra are DeePTB-Spin predictions averaged over eight snapshots per nonzero temperature and condition. Calculations use $1{,}152$ atoms unless indicated, $512$ Jackson-damped KPM moments, eight stochastic spatial probes for the Cr spin DOS in \textbf{b}, and an exact trace over the $72$ primitive-cell spatial orbitals for the unfolded spectra in \textbf{c,d}. The nominal central energy resolution is approximately $107\,\mathrm{meV}$.}
\label{edfig:cri3-thermal-spectra}
\end{figure*}

\begin{figure*}[tp]
\centering
\includegraphics[width=\linewidth]{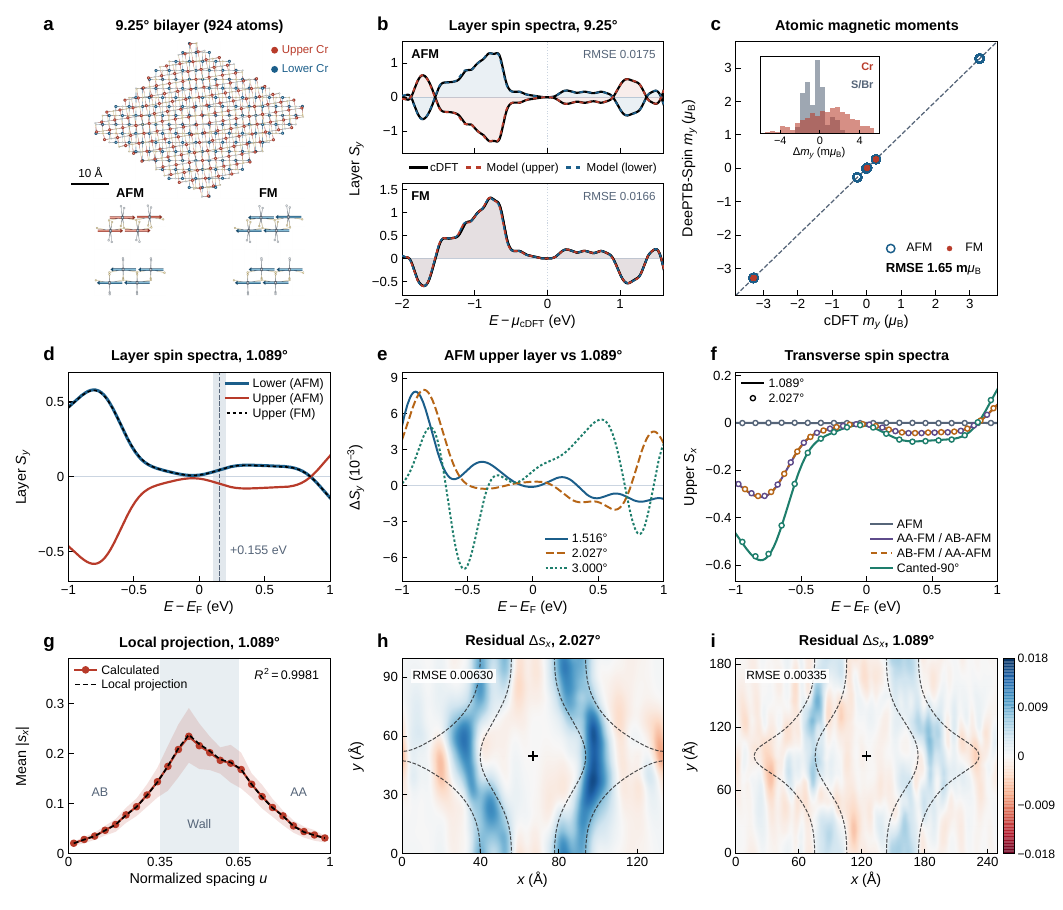}
\caption{\textbf{Layer-resolved spin spectra and local spin projection in twisted bilayer CrSBr.}
\textbf{a}, Relaxed $9.25^\circ$ bilayer (924 atoms) and side views of antiferromagnetic (AFM) and ferromagnetic (FM) interlayer configurations. The scale bar applies to the top view.
\textbf{b}, Layer spin spectra from cDFT (black) and DeePTB-Spin (coloured dashes). Root mean square errors (RMSE) in states eV$^{-1}$ atom$^{-1}$ cover both layers and 361 energies.
\textbf{c}, Easy-axis atomic moments $m_y$ for both configurations ($1{,}848$ values). The inset shows normalized distributions of model minus cDFT errors for Cr and for S and Br combined.
\textbf{d}, Layer spectra at $1.089^\circ$ ($33{,}234$ atoms, in $\mathrm{states\,eV^{-1}\,atom^{-1}}$). Shading marks the imaging window at $E_{\rm F}+0.155$\,eV ($\sigma=0.05$\,eV).
\textbf{e}, Upper-layer AFM spectra minus the $1.089^\circ$ reference.
\textbf{f}, Upper-layer transverse spectra at $1.089^\circ$ (lines) and $2.027^\circ$ (every tenth sample, staggered for the two domain textures).
\textbf{g}, Mean $|s_x|$ of upper-layer Cr sites ($\mathrm{states\,eV^{-1}\,Cr^{-1}}$) for the imposed AA-FM/AB-AFM texture at $1.089^\circ$, binned by normalized layer spacing $u$. Red shading shows the interquartile range. The projection is defined by $s_x^{\rm loc}=\sin\phi\,s_x^{90^\circ}$ using the local interlayer spin angle $\phi$ and a uniformly canted reference, with no fitted parameters; $R^2$ uses the unbinned signed spin values.
\textbf{h,i}, Residual $\Delta s_x=s_x-s_x^{\rm loc}$ ($\mathrm{states\,eV^{-1}\,Cr^{-1}}$) for the same texture type at $2.027^\circ$ and $1.089^\circ$, plotted on a common colour scale. The RMSE uses all 1,598 and 5,540 upper-layer Cr sites, respectively.
For plotting \textbf{g}, the archived residual was subtracted from $s_x$. All maps use periodic Gaussian smoothing ($\sigma=2.8$\,\AA) for display only. Crosses mark AA centres and dashed lines bound the wall region ($0.35\leq u\leq0.65$).}
\label{edfig:crsbr-val924}
\end{figure*}

\begin{figure*}[tp]
\centering
\includegraphics[width=\linewidth]{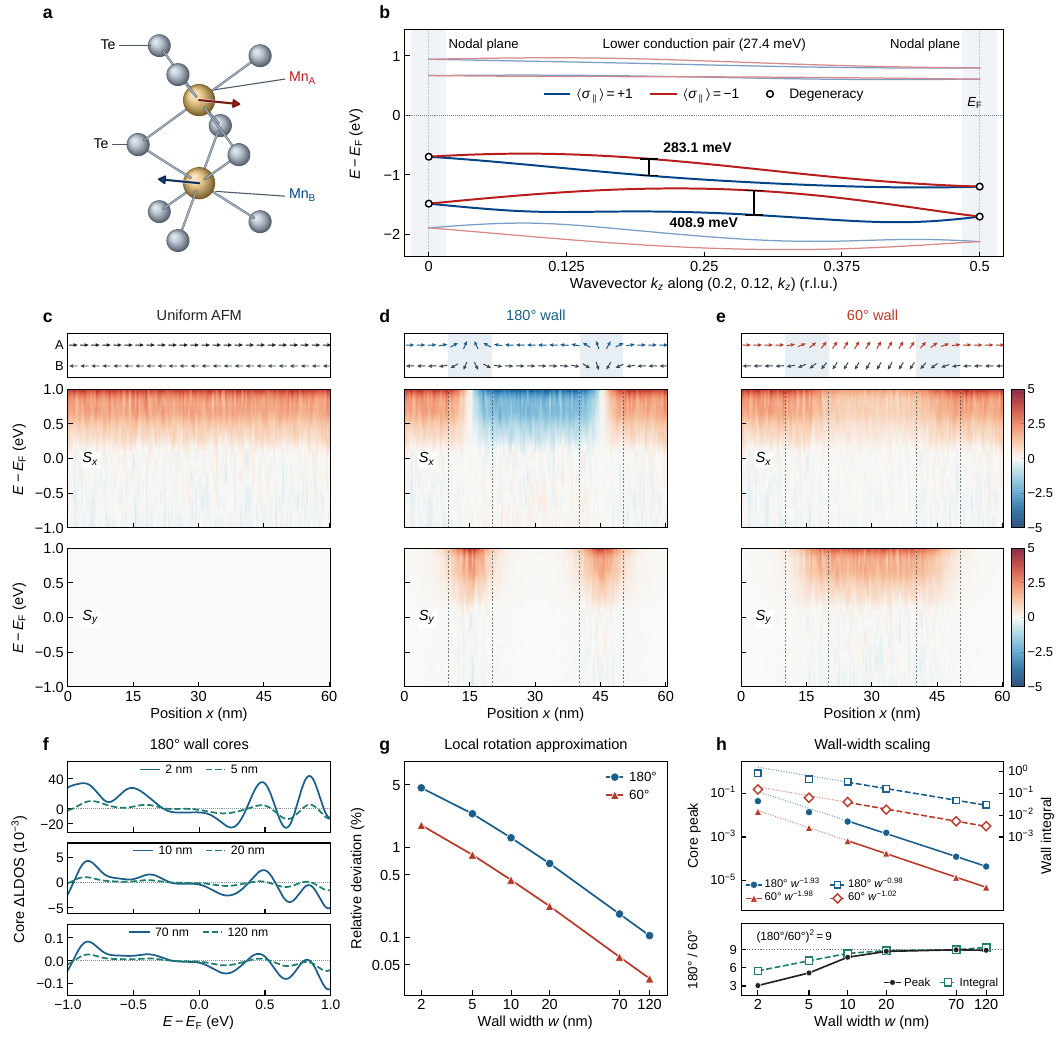}
\caption{\textbf{Spin-resolved electronic structure across MnTe domain walls.}
\textbf{a,b}, Antiparallel Mn moments and nonrelativistic bands. Circles mark nodal degeneracies and brackets mark the maximum splitting of the upper and adjacent valence pairs along the indicated path.
\textbf{c--e}, Input spins and staggered spectra $(S_{i,\mathrm A}-S_{i,\mathrm B})/2$ in states per eV per Mn. Shading and dashed lines mark 10 nm walls.
\textbf{f}, Core LDOS change relative to uniform MnTe ($10^{-3}$ states per eV per atom, separate scales).
\textbf{g}, Deviation from local spin rotation (Supplementary Section~S6.3).
\textbf{h}, Core peak (filled, states per eV per atom) and integrated response (open, states per wall). Fits use $w\geq10\,\mathrm{nm}$ with dotted extrapolations. Below, $180^\circ/60^\circ$ ratios approach the quadratic prediction of nine.}
\label{edfig:mnte-walls}
\end{figure*}

\begin{figure*}[tp]
\centering
\includegraphics[width=\linewidth]{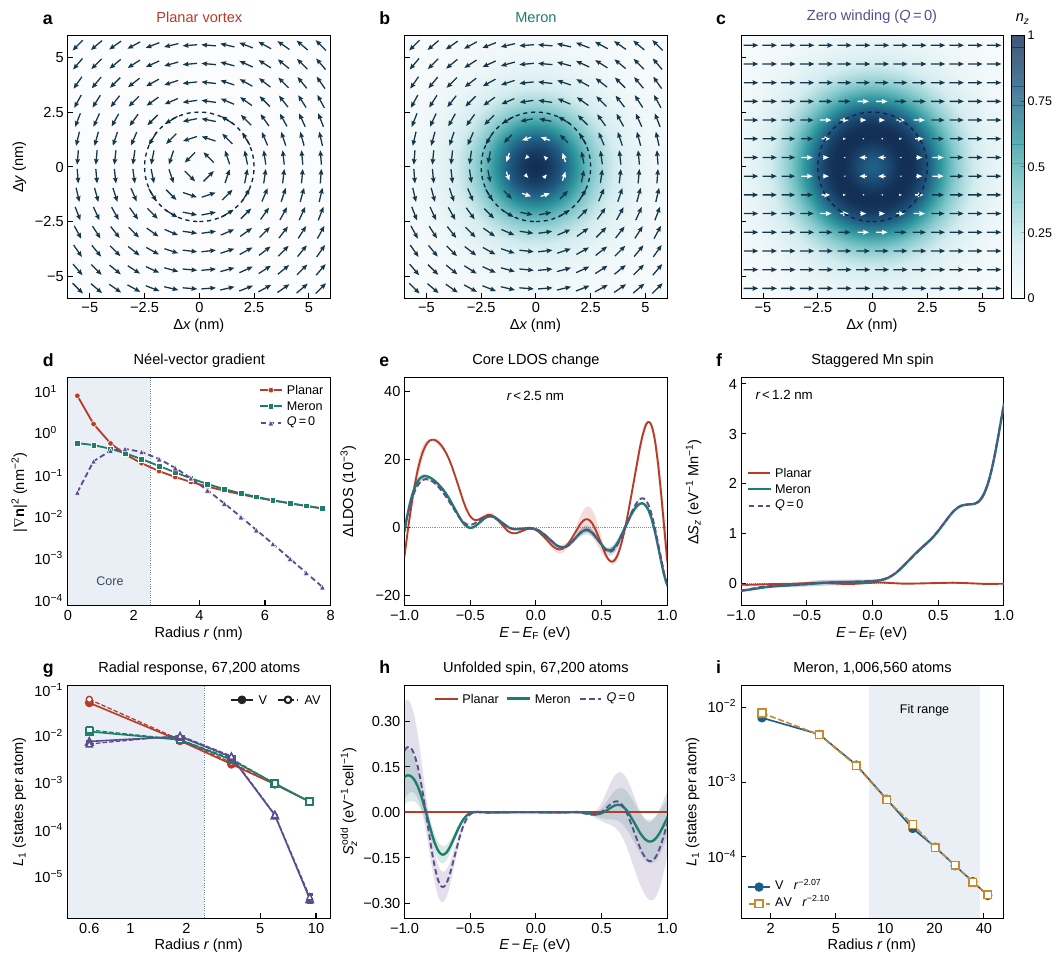}
\caption{\textbf{Electronic response to vortex and non-winding textures in MnTe.}
\textbf{a--c}, Prescribed N\'eel fields in $12\times12\,\mathrm{nm}^2$ windows at the same position in 67,200-atom cells. Arrows give in-plane components and colour gives $n_z$. Circles mark the 2.5 nm core. The planar vortex and meron share the same winding. In the $Q=0$ control the moments tilt out of plane without winding.
\textbf{d}, Squared gradients of the imposed fields, estimated from centred differences along three basal directions on Mn sublattice A and averaged in 0.5 nm annuli.
\textbf{e,f}, Changes relative to uniform MnTe at the vortex sites. LDOS is averaged over the 2.5 nm disks (1,028 atoms total) and plotted in $10^{-3}$ states per eV per atom. The spin curves give the change in $(S_{z,\mathrm A}-S_{z,\mathrm B})/2$ within 1.2 nm.
\textbf{g}, Integrated absolute change in shell-averaged LDOS, $L_1=\int_{-1}^{1}|\Delta\rho(E)|\,\mathrm{d}E$, at vortex (V) and antivortex (AV) sites and corresponding control positions. Markers show shell midpoints and plot the mean of the two seed-specific $L_1$ integrals. Shading in \textbf{d,g} marks the core. Bands in \textbf{e,f} and error bars in \textbf{g} give $\pm1$ standard error across two paired seeds.
\textbf{h}, Odd part of the unfolded spin spectrum, $[S_z(\mathbf{k}_+,E)-S_z(\mathbf{k}_-,E)]/2$ (in $\mathrm{states\,eV^{-1}\,primitive\,cell^{-1}}$), at $\mathbf{k}_\pm=(0.2,0.44,\pm0.2)$. Shading gives the conservative standard-error bound $(e_++e_-)/2$, allowing arbitrary covariance between the paired estimates (one seed, $16$ probes).
\textbf{i}, Separate 1,006,560-atom meron calculation with 5 nm cores, four probes and supercell $\Gamma$ sampling. Points use the root-mean-square radius of each annulus. Exponents come from log--log fits to five shells spanning 8--38 nm. The smaller cells in \textbf{e--g} use a $1\times1\times4$ mesh.}
\label{edfig:mnte-vav}
\end{figure*}

\end{document}